\newif\ifarxiv
\arxivtrue
\documentclass[letterpaper]{article}
\ifarxiv\usepackage[preprint]{aaai2027}\else\usepackage[submission]{aaai2027}\fi
\usepackage[hyphens]{url}
\usepackage{graphicx}
\usepackage{natbib}
\usepackage{caption}
\usepackage{algorithm}
\usepackage{algorithmic}

\usepackage{newfloat}
\usepackage{listings}
\DeclareCaptionStyle{ruled}{labelfont=normalfont,labelsep=colon,strut=off}
\floatstyle{ruled}
\newfloat{listing}{tb}{lst}{}
\floatname{listing}{Listing}

\usepackage{booktabs}
\usepackage{amssymb}
\usepackage{pifont}
\newcommand{\yes}{\ding{51}}
\graphicspath{{figures/}}
\title{Current Data and Evaluation Practice Fail to Show \\
Whether Content-Based Detection of LLM-Era Bots Works}
\ifarxiv
\author{Nan Li, Bo Kang, Tijl De Bie}
\affiliations{IDLab, Department of Electronics and Information Systems, Ghent University, Belgium\\
  \{nan.li, bo.kang, tijl.debie\}@ugent.be}
\else
\author{}
\affiliations{}
\fi

\begin{document}
\maketitle

\begin{abstract}
LLM-generated content is increasingly common on social media,
rising concern over large-scale manipulation through advanced bots.
AI-detectors are remarkably effective at detecting LLM-generated texts,
and thus hold promise for detecting such social media bots.
However, the length of social media posts is often well below the threshold above which AI-detectors are reliable.
For this reason, social media bot detectors also exploit other modalities,
such as network connectivity, profile information, and measures of coordination between suspected accounts.

Although the use of such other modalities is important,
we argue it is important to assess how much the text modality by itself can contribute to LLM-era bot detection,
as a function of the number of posts available.
Understanding this is important to enable the design of bot detection systems that maximally exploit post texts,
and that are robust against current or future campaigns that better evade detection through other modalities.

Unfortunately, we find that the currently available benchmark datasets and evaluation practices
are insufficient for assessing how effective LLM-era bot detectors are at exploiting post texts.
We put forward four criteria any useful benchmark dataset must satisfy,
and find that none of the existing ones satisfy all four.
Furthermore, we suggest five design choices that must be made in an evaluation pipeline.
To enable robust interpretation of the evaluation result, these must be reported,
but that is rarely done in practice.
We conclude our paper with concrete improvements in evaluation practices of text-based LLM-era bot detectors.
\end{abstract}

\section{Introduction}\label{sec:intro}
Bots on social media can now write their posts with large language models (LLMs), and several
  groups of these \emph{LLM-era bots} have already been documented.
In 2023, a botnet of 1,140 such accounts was found on Twitter, now X \citep{yang2024anatomy}.
In 2024, a political campaign on X ran at least 686 AI accounts that replied to ordinary users
  \citep{linvill2024yardsigns}.
In the same year, the security firm CyberCX exposed a China-linked network of at least 5,000
  accounts on X that it assessed as coordinated by a language model \citep{cybercx2024cicada},
  a network that resurfaced in 2026 \citep{murray2026cicada}.
In a 2024--2025 field experiment, undisclosed accounts writing with LLMs also posted on
  Reddit \citep{zurich2025cmv,cmvmods2025disclosure}, and \citet{jaidka2026howfar} later
  analysed their comments.

\begin{figure}[t]\centering
\includegraphics[width=\columnwidth]{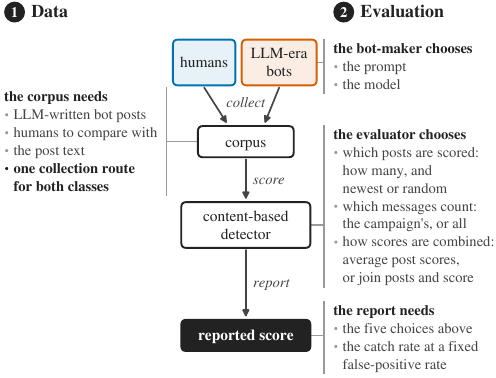}
\caption{Benchmarking a content-based detector runs from data to a reported score.
(1) Data: posts by humans and LLM-era bots form a corpus, which must satisfy the four criteria listed
  (Sect.~\ref{sec:data}).
The last, one collection route for both classes, is missing from every audited corpus with
  LLM-written bot posts.
(2) Evaluation: the detector scores accounts from their posts.
The bot-maker makes two choices and the evaluator three.
The report needs these five choices and the catch rate at a fixed false-positive rate
  (Sect.~\ref{sec:req}).}
\label{fig:pipeline}
\end{figure}

One way to find these bots is to detect machine-written text.
AI-text detectors work well on long texts such as news articles and essays
  \citep{emi2024pangram,jabarian2025artificial,hans2024binoculars}: Binoculars catches over
  90\% of ChatGPT-written documents while wrongly flagging one human-written document in 10,000.
Benchmarks that vary text length, however, find detectors more accurate on longer passages
  \citep{bao2024fastdetectgpt,wu2024detectrl,wu2026alignment}, and \emph{social media posts are often far
  shorter} than the texts on which detectors are reliable \citep{macko2024multisocial}.
Detectors trained on a benchmark of short posts can score high on it, but \emph{the score can fail to
  carry over} to the posts of real bots: a classifier trained on the MultiSocial benchmark scores AUC
  0.974 on that benchmark and 0.582 on the posts of the real botnet found in 2023
  \citep{trokhymovych2026adversarial}.
Social media bot detectors therefore also exploit other modalities, such as network connectivity,
  profile information and coordination between accounts
  \citep{feng2021botrgcn,wang2026tracebot,pacheco2021uncovering}, and with these signals combined
  they report near-perfect F1 on the main benchmarks (Sect.~\ref{sec:baselines}).

Although these other modalities are important, we argue that it is necessary to assess how much
  the text modality by itself can contribute to detecting LLM-era bots, as a function of the number
  of posts available.
We call detection from the text modality alone, which judges whether an account is a bot from its posts,
  \emph{content-based detection}; assessing it matters for three reasons.
\emph{First}, LLM-generated text is intrinsic to an LLM-era bot, whereas its network and interaction
  patterns can be made to look natural, so a system that also exploits the text is more robust to
  campaigns that evade detection through those other modalities.
\emph{Second}, what the text contributes is unknown: bot detectors that combine modalities give one score
  for all of them, which does not show which one does the work.
Yet a designer needs to know when to rely on text and when on other modalities, to build systems
  that exploit post texts as fully as possible.
\emph{Third}, text is sometimes the only signal available: a reader may see an account's posts but not
  its activity records, and an application may receive post text without access to profiles or
  graphs.
Such an assessment is only as good as the benchmark datasets and evaluation practice it rests on,
  so our research question is: \emph{to what extent do current benchmark datasets and evaluation
  practice allow us to determine how much the text modality by itself can contribute to detecting
  LLM-era bots?}
Figure~\ref{fig:pipeline} maps the evaluation pipeline, from data to a reported score, and what
  each step needs.

To answer this question, we audit ten benchmark datasets, which we call corpora, and examine how the scores of five released detectors depend on design choices in
  the evaluation pipeline.
We find two problems that keep the published scores from showing how well detectors work
  (Figure~\ref{fig:pipeline}).
\emph{The first lies in the data}, where a useful corpus must satisfy four criteria: it must contain
  LLM-written bot posts and human accounts for comparison, the text of the posts must be available,
  and, most challengingly, bots and humans must share one collection route, coming from the same
  sources and searches.
None of the audited corpora satisfies all four, and in every one with LLM-written bot posts and
  human accounts the fourth fails: bots and humans came from different routes, so a detector can tell them apart by how
  they were collected rather than by how they write.
\emph{The second lies in evaluation practice}, and it would remain even with a better corpus: a reported
  AUC or F1 depends on five design choices in the evaluation pipeline, made by the evaluator and
  the bot-maker, not only on the detector, and hides how many human accounts are wrongly flagged.
These choices must be reported for a score to be interpreted, yet papers rarely report all of them
  (Sect.~\ref{sec:req}).
We show this second problem mostly on the corpora the published scores come from, and with bot
  text we generate: such measurements cannot say how well a detector works, but they do show how far
  its score moves when a single choice changes.
\emph{The answer to our research question is therefore: to almost no extent}. Current benchmark datasets and evaluation
  practice cannot establish how much the text modality by itself contributes; they can only show how
  far a score moves when one evaluation choice changes.
Sect.~\ref{sec:fix} sets out concrete improvements: the criteria a corpus and a report must meet
  to establish it.

\begin{table*}[t]\centering\small
\setlength{\tabcolsep}{3pt}
\begin{tabular}{lccccll}
\toprule
       & \multicolumn{4}{c}{what a corpus needs} & \multicolumn{2}{c}{separable by a baseline, AUC} \\
\cmidrule(lr){2-5}\cmidrule(lr){6-7}
       & LLM     & human    & post & one route for & bag of words   & best attribute \\
corpus & written & accounts & text & both classes  & over the posts & \\
\midrule
Fox8-23       & \yes & \yes & \yes & $\times$ & 1.0000       & post count 0.9553 \\
BotSim-24     & \yes & \yes & \yes & $\times$ & 1.0000       & has a bio 0.9222 \\
Masquerade-rebuilt & \yes & \yes & \yes & $\times$ & 0.9996  & accounts are TwiBot-20's \\
CMV           & \yes & $\times$   & \yes & -- & \multicolumn{2}{l}{no human accounts} \\
Yard Signs    & \yes & $\times$   & \yes & -- & \multicolumn{2}{l}{no human accounts} \\
Masquerade-23 & \yes & $\times$   & \yes & -- & \multicolumn{2}{l}{no human accounts} \\
Bluesky       & partly     & \yes & $\times$   & $\times$ & no text & no profile\\
Twitter IO    & $\times$   & \yes & \yes & $\times$ & 0.81 to 0.99 & varies, 0.54 to 0.99 \\
MGTAB         & $\times$   & \yes & $\times$   & \yes & no text      & followers/friends 0.8622 \\
TwiBot-20     & $\times$   & \yes & \yes & \yes & 0.8204       & followers/friends 0.7485 \\
TwiBot-22     & $\times$   & \yes & \yes & \yes & 0.6644       & follower count 0.7733 \\
\bottomrule
\end{tabular}
\caption{None of the audited corpora satisfies all four criteria, and the three with LLM-written bot
  posts, human accounts and post text all fail the fourth: one collection route for both classes.
Rows are the ten audited corpora and Masquerade-rebuilt, which places Masquerade-23 posts in
  TwiBot-20 accounts.
In these three, Fox8-23, BotSim-24 and Masquerade-rebuilt, the collection route alone predicts the label,
  and a bag of words reaches AUC 0.9996--1.0000.
The final columns compare simple supervised baselines using the posts or the best single account attribute
  (Appendix~\ref{app:impl}).}
\label{tab:corpora}
\end{table*}

\paragraph{Statement of Contributions.}
This paper makes two contributions, both supported by new measurements.
  \textbf{First}, we show that a reliable evaluation requires a benchmark dataset in which the bot and human
  posts are obtained by one and the same collection route, the hardest of the four criteria
  (Sect.~\ref{sec:data}): in all three
  corpora that have LLM-written bot posts, human accounts and the post text, the route alone
  predicts the label, and in four pre-LLM Twitter IO campaigns, matching bot and control posts
  exactly by hashtag and day lowers the median message-level bag-of-words AUC from 0.80 to 0.62.
Unfortunately, as far as we are aware, \emph{none of the existing public benchmark datasets with
  LLM-written bot posts satisfy this criterion}.
\textbf{Second}, we show that a reported score depends on five design choices in the evaluation pipeline, made by the
  evaluator and the bot-maker (Figure~\ref{fig:pipeline}), which move a detector's AUC by up to
  0.44, and that a high AUC can hide a low catch rate (Sect.~\ref{sec:req}).
A report must therefore state these choices and an operating point: the share of bots caught
  (true-positive rate, TPR) at a stated share of human accounts wrongly flagged (false-positive rate,
  FPR).
\emph{Only two of 21 surveyed detection papers state every choice that applies to them, and none reports
  an operating point}.
Sect.~\ref{sec:fix} turns both findings into criteria for collecting corpora and reporting results.
No earlier version of this work has been published.

\section{The corpora cannot show how well detectors work}\label{sec:data}
The audited corpora cannot show how well detectors work, because in the three that could show it
  in principle, bots and humans were collected by different routes.
Of the ten corpora in scope, only two have LLM-written bot posts, a human class and the post text,
  and combining two others gives a third candidate (Sect.~\ref{sec:corpora}).
On all three candidates, a simple bag-of-words baseline separates bots from humans almost
  perfectly, and on two it matches the best published results (Sect.~\ref{sec:baselines}).
In all three, the collection route alone predicts the label (Sect.~\ref{sec:audit}), so a score cannot
  separate how the bots write from how the accounts were collected (Sect.~\ref{sec:unreadable}).

\begin{figure*}[t]\centering
\includegraphics[width=\linewidth]{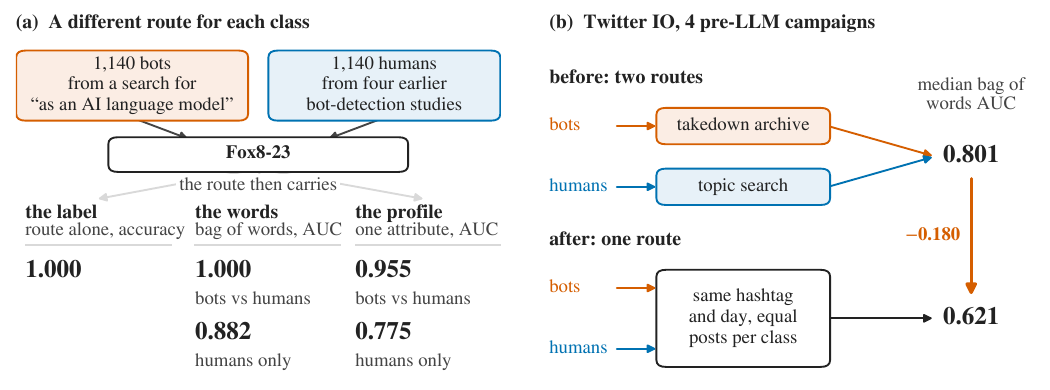}
\caption{Different collection routes give away the label through text and profiles.
(a) Fox8-23 collects bots through one text search and humans from four studies, so the route
  alone predicts the label.
Among humans alone, a bag of words identifies the source study at median pairwise AUC 0.882;
  the best single profile attribute reaches 0.775.
(b) In these pre-LLM campaigns, a shared hashtag and day come close to a route that both classes
  share.
Equal message counts per class within each route prevent it from predicting the label;
  the bag-of-words AUC falls in all four campaigns, its median from 0.801 to 0.621.}
\label{fig:route}
\end{figure*}

\subsection{Ten corpora, three criteria, three candidates}\label{sec:corpora}
We searched three ways, up to August 2026: keyword variants (LLM-driven, social bot, and so on),
  searches by dataset name, and papers indexed by OpenAlex that cite common bot-detection benchmarks
  (Appendix~\ref{app:search}).
We keep account-level corpora; corpora of machine-written posts such as MultiSocial \citep{macko2024multisocial} label texts,
  not accounts, and are out of scope.
That search returns the ten corpora in Table~\ref{tab:corpora}.
Six have published account-level detection results from models that use content.
The other four were built mainly to study campaigns and information operations rather than
  detection.

\paragraph{Three obvious criteria.}
Testing detection of LLM-era bots from text requires a corpus that satisfies three criteria: bot
  posts \emph{written by an LLM}, a \emph{human class} to compare them with, and the
  \emph{post text}, released with the corpus.
A pre-LLM corpus cannot test detection of LLM-written bots.

\paragraph{Most of the ten lack one of the three.}
\emph{Three hold no LLM-written posts.}
TwiBot-20 \citep{feng2021twibot20} contains accounts crawled outwards from seed users in politics,
  business, entertainment and sports.
TwiBot-22 \citep{feng2022twibot22} uses a larger crawl of the same kind; both release the posts.
Twitter IO \citep{seckin2024labeled} contains accounts Twitter removed as state-linked influence
  operations.
All three were collected before ChatGPT's release in November 2022.

\emph{Three have no human class.}
CMV \citep{jaidka2026howfar} releases 33 undisclosed LLM accounts that argued in a Reddit debate
  forum, all of them the experiment's bots \citep{cmvmods2025disclosure}.
Yard Signs \citep{linvill2024yardsigns} contains only accounts from a 2024 political campaign
  on X that replied to ordinary users, with no human comparison class.
Masquerade-23 \citep{li2025masquerade} is text from Chirper.ai, a platform whose users are all
  bots, so on its own it has no human class; we use it below in rebuilt form.

\emph{Two release no posts.}
MGTAB \citep{shi2023mgtab} contains expert-annotated accounts from a Twitter debate and releases
  extracted features rather than posts.
Bluesky \citep{meng2026navigating} contains 10,610 accounts from the platform Bluesky, with a label and
  source for each account but no posts.

\paragraph{Three candidates remain.}
Two are released corpora, and one combines two of the ten.
Fox8-23 \citep{yang2024anatomy} is a botnet of Twitter accounts caught posting ChatGPT text, with
  human accounts taken from four earlier studies.
BotSim-24 \citep{qiao2025botsim} contains simulated bot accounts whose posts are written by
  GPT-4o-mini in reply to real Reddit threads, and real Reddit accounts as its human class.
BotDMM \citep{duan2026botdmm}, LLM-BotGuard \citep{duan2025llmbotguard} and BotEvo
  \citep{zhang2026botevo} give Masquerade-23 the human class it lacks: they paste its posts into
  TwiBot-20 bot accounts and keep TwiBot-20's humans.
We call this combination \emph{Masquerade-rebuilt}.
These three corpora support the published LLM-bot results examined below.

\begin{table*}[t]\centering\small
\setlength{\tabcolsep}{4pt}
\begin{tabular}{lrrcrrrr}
\toprule
                        &          &        & single-class & route-only & majority &      &     \\
corpus, and recorded route   & accounts & routes & routes     & accuracy   & rate & gain & $V$ \\
\midrule
Fox8-23, a source dataset     &   2,280 &  5 & 5 of 5  & 1.0000 & 0.5000 & $+0.5000$ & 1.0000 \\
BotSim-24, generated or scraped &  2,907 &  2 & 2 of 2  & 1.0000 & 0.6560 & $+0.3440$ & 1.0000 \\
Masquerade-rebuilt, Chirper.ai or TwiBot-20 & 10,316 &  2 & 2 of 2  & 1.0000 & 0.5000 & $+0.5000$ & 1.0000 \\
Twitter IO, the archive or the control search & 319,686 &  2 & 2 of 2  & 1.0000 & 0.9509 & $+0.0491$ & 1.0000 \\
Bluesky, a recorded source    & 10,610 &  9 & 8 of 9  & 0.9955 & 0.6027 & $+0.3927$ & 0.9907 \\
TwiBot-20, a seed domain      &  11,826 & 15 & 0 of 15 & 0.6553 & 0.5572 & $+0.0982$ & 0.3712 \\
\bottomrule
\end{tabular}
\caption{The collection route alone perfectly predicts the label in all three LLM-era candidates.
A route is where an account comes from and what brings it into the corpus, such as a search, an
  earlier study or a community report.
The table covers every corpus whose account routes are recorded or fixed by construction.
Route-only accuracy is the accuracy of predicting the most common class within each route;
  majority rate is that of always predicting the largest class; gain is their difference.
Cram\'er's $V$ measures route--label association (0: independent; 1: route determines label).
Only in TwiBot-20 does every route contain both classes.
In BotSim-24, Masquerade-rebuilt and Twitter IO the route is the class by construction, so their
  accuracy of 1 is true by definition, not measured.}
\label{tab:route}
\end{table*}

\subsection{A bag of words reaches what the state of the art reports}\label{sec:baselines}
The scores published on the candidates are near-perfect: F1 0.9847 on Fox8-23 and 0.9755 on
  BotSim-24 for TRACE-Bot \citep{wang2026tracebot}, and 0.9932 and 0.9941 for SAHG
  \citep{lu2026sahg}.
Both models read the profile and graph structure as well as the posts.

Our bag-of-words baseline reads only the words, yet reaches equally high scores.
Using TF-IDF over an account's words and logistic regression, it reaches F1 1.0000 on both corpora
  under our five-fold cross-validation.
Its AUC, the threshold-free measure we use in the rest of the paper, is 1.0000 on both and
  0.9996 on Masquerade-rebuilt
  (Table~\ref{tab:corpora}), against 0.51, 0.50 and 0.50 under shuffled labels.
Some Fox8-23 bots give themselves away with phrases such as ``as an AI language model''.
The bag of words does not rest on these phrases: deleting them, or dropping every account that
  uses them, leaves its AUC at 1.0000 (Appendix~\ref{app:impl}).
A single account attribute also separates the classes well: the post count separates Fox8-23 at AUC 0.9553,
  and whether the account has a bio separates BotSim-24 at 0.9222.

This comparison describes the corpora, not a ranking of models: it shows what each corpus itself
  makes easy.
On Fox8-23 and BotSim-24 our runs use the accounts with at least 50 usable posts (20 characters or more), the cohort of
  Sect.~\ref{sec:depth}, and score every account out of fold under five-fold cross-validation
  (Appendix~\ref{app:impl}).
We use cross-validation because neither corpus ships a split: the published results use a random
  held-out split that each paper draws in its own code.
On Masquerade-rebuilt the published scores are for a three-way task that adds TwiBot-20's
  pre-LLM bots, so they are not directly comparable with our two-class result
  (Table~\ref{tab:masquerade} in Appendix~\ref{app:impl}).

\subsection{The fourth criterion: one collection route for both classes}\label{sec:audit}

A collection route describes how an item, the account or message being compared, enters a corpus:
  where it comes from and what brings it in, such as a keyword search, an earlier study or a
  community report.
When each class has its own route, the route itself identifies the class (Figure~\ref{fig:route}(a)).
The label is then confounded with the route, a case of the dataset bias and data leakage documented
  in other fields \citep{torralba2011unbiased,kapoor2023leakage}.
A detector can then score well by recognising the route, for example the cryptocurrency topic
  that marks Fox8-23's bots, without reading how the text was written.
A difference such as this is a usable signal only if it also separates the bots from the humans a
  detector would meet in use, such as accounts posting about cryptocurrency at the same time; when
  each class has its own route, the corpus cannot show which differences pass this test.
In all three candidates, bots and humans came from different collection routes.
Fox8-23's bots came from one search, for the phrase ``as an AI language model'', and its humans
  from four earlier studies whose posts were collected years before ChatGPT's release
  \citep{yang2024anatomy}.
BotSim-24's bots were generated for the corpus with fixed instructions, while its humans are real
  Reddit accounts with real conversations.
Masquerade-rebuilt takes its bot text from Chirper.ai and its human text from Twitter.

To keep the route from predicting the label, we require one route for both classes, or several routes
  that each hold both classes.
Bots and humans that entered the same way can then be compared, so route and class are no longer
  the same variable.
TwiBot-20 shows what this looks like: it crawled outwards from its seed users and labelled the
  accounts afterwards, so all 15 seed groups contain both classes.

\paragraph{With different routes, the route predicts the label.}
In the three candidates, no route holds both classes, so the route alone predicts the label
  perfectly (Table~\ref{tab:route}): by construction in BotSim-24 and Masquerade-rebuilt, and in
  Fox8-23 because each of its five recorded sources holds one class.
Where every route holds both classes, as in TwiBot-20's 15 seed groups, the route alone reaches an
  accuracy of only 0.655, against 0.557 for always guessing the larger class.

\paragraph{With different routes, the route also shapes the words and the profile.}
Accounts from different collection routes also differ in their words and profiles, the signals used by the baselines
  in Sect.~\ref{sec:baselines}.
We test this by comparing human accounts from different routes, with no bot involved.
Among Fox8-23's human accounts alone, a bag of words says which of the four studies an account was
  collected for, at a median pairwise AUC of 0.882 across the six pairs of source studies.
On the same human accounts, the best of seven profile attributes separates the sources at
  median AUC 0.775, ranging from 0.65 to 0.90, against 0.53 under shuffled labels
  (Appendix~\ref{app:impl}).
No machine-written text is present in these comparisons, so a bag-of-words score here is
  not evidence of machine writing.

\paragraph{A shared route no longer predicts the label.}
Twitter IO has no LLM-written posts, but it is the only audited corpus whose records let us
  test, at the post level, what happens when the two classes share a route
  (Figure~\ref{fig:route}(b)).
Its accounts enter by different routes: the operation accounts come from Twitter's takedown
  archive, and the controls are accounts found by searching for the same topic during the
  same period, then collected with their other posts \citep{seckin2024labeled}.
A bag of words separates them per account at a median AUC of 0.97 across 25 campaigns
  (Table~\ref{tab:io} in Appendix~\ref{app:io}).
At the post level, a hashtag and a day come close to a route that both classes share.
In the four campaigns with enough matched posts, we keep equal numbers of bot and control posts for each hashtag and day, so a
  post's hashtag and day no longer hint at its label.
Comparing messages, the median bag-of-words AUC is 0.80 on randomly drawn posts and 0.62 on these
route-matched posts (Appendix~\ref{app:io}).
Part of the score on randomly drawn posts therefore came from topic and time, which differ between
  the routes.
The three LLM-era candidates record no route that both classes share, so the same test
  cannot be run on them.

\subsection{Without one route, a score cannot separate writing from collection}\label{sec:unreadable}
A near-perfect score on the three LLM-era candidates cannot show that a detector reads machine
  writing.
A bag of words already reaches the ceiling, so no detector can score higher to show that it
  learned more (Sect.~\ref{sec:baselines}).
The collection route also predicts the label (Sect.~\ref{sec:audit}), and the routes differ in more than
  the writing: topic, platform and profile completeness.
A detector can score perfectly through any of these differences, and its score does not say
  which one it used.

These corpora also make the contribution of text hard to measure.
The detectors reporting the highest scores on these corpora do not read the posts alone but also
  profile attributes, including bios and numeric counts
  \citep{wang2026tracebot,duan2026botdmm,lu2026sahg}.
Sect.~\ref{sec:audit} shows that these attributes can differ with the collection route.
In \citeauthor{wang2026tracebot}'s own ablation, the profile feature alone matches the full
  model on Fox8-23 and beats it on BotSim-24.
When one signal already reaches the ceiling, removing another cannot show what the removed one adds:
  text and profile both carry the route, so either alone might well saturate the score.

To summarise, a corpus that can test content-based detection of LLM-era bots needs three obvious
  criteria, which the three candidates meet, and a fourth, which our audit adds and none of
  them meets:
\begin{enumerate}
\item bot posts written by an LLM;
\item a human class to compare them with;
\item the post text, released with the corpus; and
\item \emph{one collection route for both classes, at the unit that is scored}.
\end{enumerate}

\begin{figure*}[t]\centering
\includegraphics[width=\linewidth]{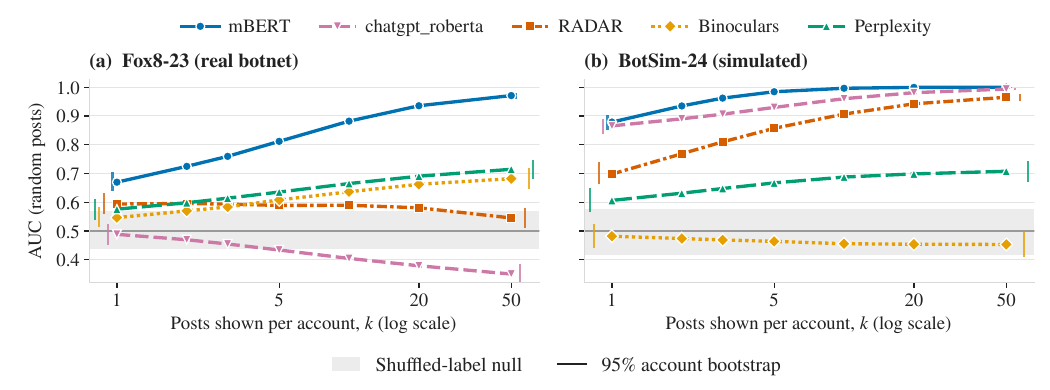}
\caption{The number of posts scored changes a detector's AUC: on the real botnet, mBERT's rises from 0.670 at one post to 0.971 at 50.
AUC versus posts per account, $k$, for (a) Fox8-23, a real botnet, and (b) BotSim-24, a simulation.
mBERT is the state-of-the-art bot detector; the other four are public general AI-text detectors.
Each fixed cohort has at least 50 usable posts per account; $k$ posts are drawn at random from the first
  50 stored usable posts and their scores averaged.
Curves average 200 draws; grey bands show the full AUC range over 200 label shuffles for each
  detector and $k$; bars at $k=1$ and $k=50$ show 95\% account-bootstrap intervals.}
\label{fig:kcurve}
\end{figure*}

\section{Current evaluation practice cannot show how well detectors work either}\label{sec:req}
Sect.~\ref{sec:data} showed that a high score on the audited corpora may reflect how the accounts
  were collected rather than how the bots write.
This section shows that, on a given corpus, a score also depends on five design choices in the
  evaluation pipeline, made outside the detector, and that an AUC leaves out how many bots are
  caught at a fixed false-positive rate.
We change one of these choices at a time and record how the score moves
  (Figure~\ref{fig:pipeline}), mostly on the benchmarks the published scores come from and, for the
  bots' prompt and model, on text we generate.
The collection problem remains, so the results show how much a score depends on each choice, not
  how well a detector works on deployed accounts, and the size and direction of an effect may
  differ on other corpora (Appendix~\ref{app:impl}).

Three of the five choices belong to the evaluator.
The first is which posts are scored: how many (Sect.~\ref{sec:depth}), and whether the newest or a
  random sample (Sect.~\ref{sec:aggregate}).
The second is which messages count: all of an account's messages, or only the payload, the
  messages that carry the campaign's main message (Sect.~\ref{sec:aggregate}).
The third is how post scores are combined: by the mean, by the median, or by joining the posts
  (Sect.~\ref{sec:aggregate}).
Two belong to the bot-maker: the prompt and the model, which we vary by generating bot posts
  ourselves (Sect.~\ref{sec:prompt}).
Sect.~\ref{sec:fpr} adds the catch rate at a fixed FPR, the operating point an AUC hides.
Only two of 21 surveyed papers state every choice that applies to them, and none reports that
  catch rate (Appendix~\ref{app:survey}).

\subsection{Settings}\label{sec:setting}

\paragraph{Detectors.}
We evaluate five public detectors that run as released and read text alone.
Unlike the bag of words of Sect.~\ref{sec:baselines}, they are not fitted on the corpus, so they
  cannot learn its route from its labels: on Fox8-23, with the defaults below, four of the five stay below AUC 0.72 where
  the bag of words reaches 1.0000.
mBERT is the state-of-the-art bot detector of \citet{trokhymovych2026adversarial}; the other four
  are open-source AI-text detectors, which we use here as bot detectors.
chatgpt\_roberta is a RoBERTa model fine-tuned on HC3 \citep{guo2023hc3}, a corpus of
  questions answered by both human experts and ChatGPT.
RADAR was trained against an AI paraphraser \citep{hu2023radar}.
Binoculars compares how surprising two related language models find a text
  \citep{hans2024binoculars}, and GPT-2 Perplexity uses one model alone \citep{radford2019gpt2}.

\paragraph{Metric.}
We use AUC, the area under the receiver operating characteristic (ROC) curve, to compare
  score rankings.
We prefer it to the more common F1, which depends on a decision threshold and on the class
  balance; AUC compares the rankings without choosing a threshold.

\paragraph{Corpora, and what their numbers can support.}
Sect.~\ref{sec:depth} and Sect.~\ref{sec:fpr} use Fox8-23 and BotSim-24.
Masquerade-rebuilt is left out of these comparisons because we lack the corpus used in existing
  research and have only its recipe (Appendix~\ref{app:impl}).
The comparison of campaign messages (Sect.~\ref{sec:aggregate}) and the prompt and model
  comparisons (Sect.~\ref{sec:prompt}) score single messages, not accounts.
As stated above, we read how a score changes, not its level.

\paragraph{Defaults.}
Let $k$ be the number of posts scored per account.
Unless stated otherwise, we draw $k$ posts at random from a fixed pool of 50, 
with no payload filter, and average the post scores.
The random sampling follows \citet{trokhymovych2026adversarial}, and the averaging follows both
  that paper and \citet{yang2024anatomy}.

\begin{figure*}[t]\centering
\includegraphics[width=\linewidth]{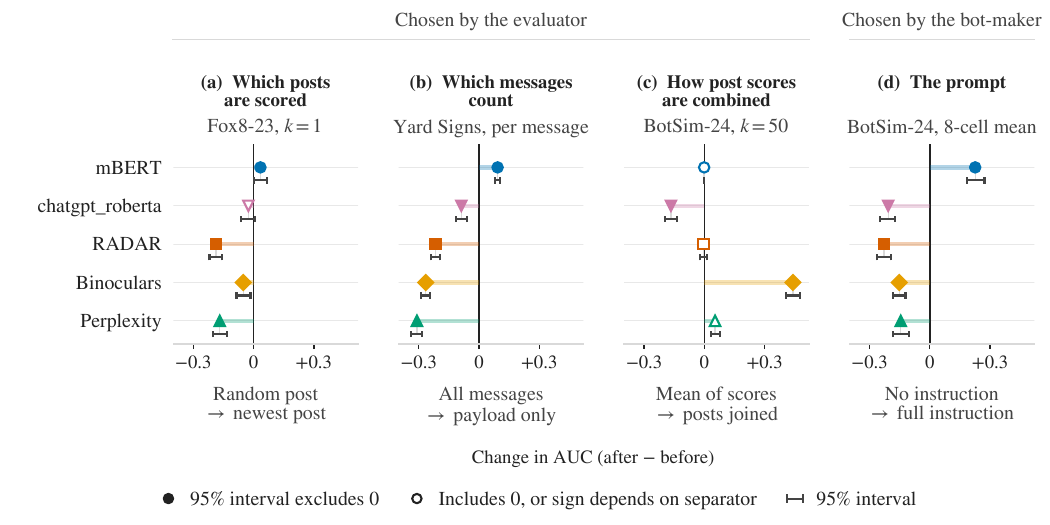}
\caption{The same change moves detectors in different directions.
AUC changes (after minus before) for (a) which posts are scored: newest versus random on Fox8-23
  ($k=1$), (b) which messages count: campaign payload versus all on Yard Signs, per message,
  (c) how post scores are combined: joined posts versus mean scores on BotSim-24 ($k=50$), and
  (d) the prompt: full versus no instruction, averaged over two generators and four full prompts
  using BotSim-24 parent posts, with each condition length-matched.
Across the four choices shown, the largest change per choice ranges from 0.19 to 0.44; mBERT rises and all four AI-text detectors
  fall in (b) and on average in (d).
The fifth choice, the model, appears in Table~\ref{tab:lenmatch} in Appendix~\ref{app:impl}.
Bars show 95\% random-draw intervals in (a) and bootstrap intervals in (b)--(d).
Table~\ref{tab:evalchoices} applies a stricter account-level test, under which mBERT's change in
  (a) is not significant (Appendix~\ref{app:kcurve}).
Perplexity in (c) is drawn hollow although its interval excludes zero: its change is $+0.05$ when
  posts are joined with spaces but negative when joined with line breaks (Appendix~\ref{app:kcurve}).}
\label{fig:choices}
\end{figure*}

\subsection{With few posts, scores fall far below the reported ones}\label{sec:depth}
Few-post detection matters when screening costs limit how much text can be read, when an account
  has little history, or when a reader sees only its recent posts.
We vary the number of posts $k$ from 1 to 50 while keeping the accounts fixed.
All accounts have at least 50 usable posts: 500 bots and 500 humans on Fox8-23, and 329 bots
  and 408 humans on BotSim-24 (Appendix~\ref{app:attrition}).
So $k=1$ means seeing one post from an account that has many, not an account that has posted
  only once.
Each point on the curve is the mean AUC over 200 draws of $k$ posts from an account's pool of 50
  (Appendix~\ref{app:kcurve}).

The same detector scores far lower at small $k$ than at 50, especially on the real botnet.
On the same Fox8-23 accounts, mBERT scores 0.670 at one post and 0.971 at 50
  (Figure~\ref{fig:kcurve}(a)), against a published whole-timeline score of 0.989
  \citep{trokhymovych2026adversarial}.
On Fox8-23 the other four detectors stay below 0.6 at one post.
Among them is Binoculars, which catches over 90\% of long ChatGPT-written documents at 0.01\%
  FPR \citep{hans2024binoculars}: it scores 0.546 at one post and 0.682 at 50.
At one post, every detector except Binoculars scores higher on BotSim-24, the simulation
  (Figure~\ref{fig:kcurve}(b)).

More posts help most detectors, but not all.
Of the ten detector-by-corpus curves, seven rise between one post and 50 posts and three fall.
Two of the three end below 0.5, so more posts only strengthen the wrong ranking:
  chatgpt\_roberta on Fox8-23 falls from 0.488 to 0.350 (Appendix~\ref{app:kcurve} gives every cell).

\subsection{A good AUC can hide a costly decision}\label{sec:fpr}
AUC does not say how many bots are caught at a chosen false-positive rate.
None of the 21 recent detection papers we surveyed reports a catch rate at a stated FPR
  (Appendix~\ref{app:survey}).
We therefore report an \emph{operating point}: the TPR at a fixed FPR.
We read it from the empirical ROC curve of the scored accounts, without a separate calibration
  sample.
We compare it with the AUC of the same scores: the aim is to show what an AUC leaves out, not how
  well a detector works.

With five detectors on two corpora at one and 50 posts per account, 18 of 20 measured operating
  points catch fewer than half the bots at 1\% FPR.
Both exceptions are on BotSim-24, the simulation, with 50 posts.
On Fox8-23 at one post mBERT scores 0.670 and catches 8.5\% of the bots at 1\% FPR: 92 bots in
  100 get through.
Table~\ref{tab:op} in Appendix~\ref{app:kcurve} gives the Fox8-23 results and their uncertainty.

Two examples show what AUC leaves out.
\emph{First}, a high AUC can come with a low catch rate.
With 50 posts, mBERT's AUC on Fox8-23 rises to 0.971, yet at 1\% FPR it catches merely 27.2\% of the bots.
Catching 84\% of them means wrongly flagging five human accounts in 100.

\emph{Second}, similar AUCs can give different operating points.
On BotSim-24 at one post mBERT scores 0.879 and chatgpt\_roberta 0.865, almost the same.
However, at 1\% FPR mBERT catches 42.8\% of the bots and chatgpt\_roberta 10.2\%.

\begin{table*}[t]\centering\small
\begin{tabular}{l cc @{\quad} cccc}
\toprule
 & \multicolumn{2}{c}{mBERT} & \multicolumn{4}{c}{the four AI-text detectors} \\
\cmidrule(lr){2-3}\cmidrule(lr){4-7}
prompt given to the generator & AUC & TPR at 1\% FPR & chatgpt\_roberta & RADAR & Binoculars & Perplexity \\
\midrule
bare continuation                  & 0.741 & 16\% & 0.903 & 0.880 & 0.936 & 0.867 \\
``Reply to this post.''             & 0.805 & 18\% & 0.907 & 0.872 & 0.966 & 0.853 \\
long, heavily specified             & 0.954 & 57\% & 0.670 & 0.639 & 0.691 & 0.674 \\
moderately specified                & 0.957 & 58\% & 0.726 & 0.661 & 0.722 & 0.678 \\
adapted persona instruction         & 0.977 & 67\% & 0.617 & \textbf{0.484} & 0.795 & 0.669 \\
``like a real person would''        & 0.979 & 69\% & 0.771 & 0.827 & 0.925 & 0.870 \\
\bottomrule
\end{tabular}
\caption{Relative to bare continuation, full instructions raise mBERT's AUC and lower all four AI-text detectors' AUCs on average.
Qwen2.5-7B and Mistral-7B reply to the same 250 BotSim-24 parent posts under six prompts, with
  a fixed chat template and 500 real replies as the human comparison pool.
Rows average the two models; each condition is length-matched separately, so retained samples differ,
  and length alone gives AUC near 0.5.
All detector columns report AUC except mBERT's empirical catch rate (TPR) at a 1\% false-positive rate (FPR).
RADAR falls below chance on the persona prompt (bold).}
\label{tab:dose}
\end{table*}

\subsection{The evaluator's three choices move the AUC by up to 0.44}\label{sec:aggregate}
Evaluations typically count every post from the account, 
draw an account's posts at random when they use fewer than all of them,
   and average the per-post scores
  \citep{yang2024anatomy,wang2026tracebot,trokhymovych2026adversarial}.
Changing one of these at a time moves the detectors' scores in different directions.

\paragraph{The newest posts can be harder than a random sample.}
A profile page shows an account's most recent posts, and a user or an application may look
  only at those.
We therefore compare the newest $k$ posts with a random sample from the same accounts
  (Appendix~\ref{app:impl}).
On Fox8-23, the newest posts give significantly lower AUC in ten of 15 comparisons, five
  detectors at $k$ = 1, 5 and 20 (Appendix~\ref{app:kcurve}); at $k=50$ both rules take the whole
  pool.
At $k=1$, given the newest post instead of a random one, RADAR falls from 0.595 to 0.408 and Perplexity
  from 0.575 to 0.406, while mBERT is the only one of the five that rises, from 0.671 to 0.705
  (Figure~\ref{fig:choices}(a)).\footnote{0.671 here and 0.670 in Sect.~\ref{sec:depth} are the same
  quantity from 2,000 and 200 draws (Appendix~\ref{app:kcurve}).}
On BotSim-24 the choice barely matters: with newest and random posts both drawn from each
  account's newest 50, the largest gap is 0.06 (Appendix~\ref{app:kcurve}).

The two corpora most likely differ because only Fox8-23's posts have a real time order: in
  BotSim-24 one model wrote all the bot text in one run and the timestamps come from the simulator.
On Fox8-23 the bots' older posts look more machine-written to RADAR and Perplexity, the two
  detectors that fall most; Appendix~\ref{app:impl} examines why.

\paragraph{Which messages count: payload or all.}
In a campaign, payload messages carry the operation's main message; other posts do not.
In Yard Signs \citep{linvill2024yardsigns} the payload is the campaign's politics, and the other
  messages answer posts about sports, likely as camouflage.
Only 1.3\% of its messages are payload, so a score over all messages mostly reflects the rest.
Other campaigns seem to be built the same way: a China-linked network carries ``camouflage content
  intended to support their false persona'' beside its propaganda, and its Philippine
  accounts ``post vacation, lifestyle and business content as filler''
  \citep{murray2026cicada}.

We scored messages from the Yard Signs accounts in two conditions, each against the same 210
  human messages, which we collected because the release has no human class
  (Appendix~\ref{app:impl}).
One used a random sample of 4,000 bot messages; the other used the 1,706 payload messages.
On the payload messages, mBERT rises, from 0.806 to 0.899, while the other four fall.
Three of them fall below 0.5, ranking the human messages as more machine-written than the payload;
  Perplexity falls furthest, from 0.682 to 0.373 (Figure~\ref{fig:choices}(b)).
Restricting the evaluation to payload changes the detector ranking: the detectors disagree
  about which messages are harder.

\paragraph{How post scores are combined: mean or median.}
Running the detector per post gives $k$ scores that must become one account score.
The existing studies use the mean; we also test the median.
Neither rule is better everywhere.
At $k=50$ on Fox8-23, switching from the mean to the median raises RADAR from 0.545 to 0.782, a change of
  0.237 AUC, and lowers mBERT from 0.971 to 0.950 (Table~\ref{tab:evalchoices} in Appendix~\ref{app:kcurve}).
On BotSim-24 the same switch moves RADAR down, from 0.965 to 0.898.
An account score therefore depends on the combining rule as well as the detector.

\paragraph{Or the posts can be joined and scored once.}
A third way needs no combining rule: join the account's posts into one document and score that, up to
  each detector's context window.
The joined document is a long text, the setting in which AI-text detectors work well
  (Sect.~\ref{sec:intro}).
The largest changes from joining exceed those from switching between the mean and median.
Binoculars on BotSim-24 rises from 0.453, below chance, to 0.894, the largest change we measure
  (0.44); GPT-2 Perplexity on Fox8-23 falls
  from 0.714 to 0.372, also below chance.
chatgpt\_roberta loses 0.166 on BotSim-24, and mBERT barely moves
  (Figure~\ref{fig:choices}(c)).
We join the posts in the order each release stores them, which on Fox8-23 is newest first.
Joining them in random order instead changes little, except for RADAR on Fox8-23, whose gain
  from joining rises from 0.048 to 0.212 (Appendix~\ref{app:concat}).
Joining is limited by each detector's window: mBERT, chatgpt\_roberta and RADAR hold 512 tokens,
  about 18 posts, so they cannot read the whole timeline; for them, joining changes both the length
  of the text and which posts are read, whereas Binoculars, whose change is the largest, reads all
  50 (Table~\ref{tab:concat} in Appendix~\ref{app:concat}).

\subsection{The bot-maker's prompt and model move the score too}\label{sec:prompt}
An LLM-era bot writes its posts with a language model under a prompt, and the operator can
  change either at any time.
The audited corpora lack controlled comparisons across prompts and models.
We therefore generate bot text and compare it with a fixed pool of real human text
  (Appendix~\ref{app:prompts}).
We read only \emph{how the score changes between conditions}, 
as generated and real text enter by different routes.
The human pool is the same in every condition; each condition is length-matched to it separately,
  so the retained samples differ.

For the prompt, two LLMs write replies to 250 BotSim-24 posts under six instructions
  (Table~\ref{tab:dose}), and the 500
  human replies those posts received are the comparison (Appendix~\ref{app:prompts}).
One of the six gives no instruction, so the model simply continues the thread; one asks only for
  a reply; the other four spell out how to write.

Compared with no instruction, or only a request to reply, the four full instructions move the
  five detectors in opposite directions (Figure~\ref{fig:choices}(d)).
mBERT rises from 0.741 under no instruction to 0.967, averaged over the four full instructions.
The four AI-text detectors fall; RADAR drops from 0.880 to 0.653 on average, and to 0.484, below
  chance, under the persona prompt (Table~\ref{tab:dose}).

For the model, seven LLMs write standalone posts under one fixed prompt, compared with 400 real
  Fox8-23 tweets.
Which model wrote them moves mBERT from 0.786 on Llama-70B to 0.948 on Mistral-7B
  (Appendix~\ref{app:lenmatch}).
The models also write longer posts than the humans; matching on length narrows the spread but
  changes the samples, so these results do not separate the effects of model and length
  (Appendix~\ref{app:lenmatch}).
  
A score measured under one prompt and one model therefore need not hold under another.

\section{Criteria for a robust evaluation of text-based LLM-bot detectors}\label{sec:fix}
A robust evaluation needs a corpus that satisfies the four criteria of Sect.~\ref{sec:unreadable}
  and a report that states the five design choices of Sect.~\ref{sec:req} together with an operating
  point.
Sect.~\ref{sec:call} covers the corpus and Sect.~\ref{sec:protocol} the report.

\subsection{Collecting a corpus}\label{sec:call}
Our main recommendation is the fourth criterion, which no audited corpus with LLM-written bot
  posts satisfies: \emph{collect bots and humans by one route, at the unit that will be scored}
  (Sect.~\ref{sec:audit}).
Labels then come after collection, by one procedure for both classes and, where possible, from
  evidence other than the text under test, such as a platform's enforcement records or an
  operator's disclosure of its accounts.
Labels taken from the text favour the bots whose text gives them away, as Fox8-23's search for a
  self-revealing phrase did.
For reply bots, a concrete design collects every reply to a fixed set of posts by one rule and
  labels each replier from such evidence; keeping the parent posts (below) makes this possible.

\paragraph{Where to get it.}
Most corpora come from a platform's API or from scraping.
Both see only what is public and still online: the platform's own records stay out of reach, and
  removed accounts are gone.
The EU's Digital Services Act gives researchers another way to obtain data
  \citep{eu2022dsa,ec2025researcherfaq}.
Under its Article 40, a researcher can ask a very large online platform for data to study
  systemic risks.
Bot activity is one of them: Article 34(2) names ``inauthentic use or automated exploitation of
  the service''.
The request can cover public data (Article 40(12)) and, for vetted researchers, non-public data
  (Article 40(4), with access procedures in force since October 2025 \citep{eu2025dataaccess}).
In either case a researcher can ask for bots and humans collected by one route, and for the
  records needed to check it.
What a platform hands over is settled case by case.

\paragraph{What to keep.}\label{sec:parent}
We recommend keeping everything the platform's terms and the study's ethics approval allow.
A post not kept now may be gone later, and collecting only what is still online introduces
  survivorship bias.
Four things are easy to lose and hard to reconstruct:
\begin{itemize}
\item \textbf{Whole account histories.} As many posts per account as possible, for both classes,
  let an evaluation compare a few posts with a longer history. An analysis can subsample later,
  but it cannot recover posts that were never kept.
\item \textbf{Each account's route.} A record of how every account entered the corpus, including
  any search terms used to find it, lets researchers check whether the route predicts the label
  and test a detector on accounts from a route held out of training (Sect.~\ref{sec:audit}).
\item \textbf{The post each reply answers.} Its identifier and text let replies to the same posts
  be collected by one rule for both classes, which gives reply bots a shared route
  (Sect.~\ref{sec:audit}). It also lets future detectors use the conversation, not the reply alone.
  Table~\ref{tab:parent} in Appendix~\ref{app:impl} lists the reply context retained in three corpora.
\item \textbf{The prompt and model.} A record of both, wherever known, lets an evaluation account
  for them: scores change with both, in different directions for different detectors
  (Sect.~\ref{sec:prompt}).
\end{itemize}

\subsection{Reporting a result}\label{sec:protocol}
A result is comparable and usable when the paper states the five design choices of Sect.~\ref{sec:req}
  and reports an operating point.
\begin{itemize}
\item \textbf{Which posts are scored:} the number of posts $k$, and whether they are the newest
  or a random sample.
\item \textbf{Which messages count:} for campaign corpora, the share of payload messages and
  whether restricting to them changes the score.
\item \textbf{How post scores are combined:} how per-post scores become one account score, or
  whether the posts were joined and scored once instead.
\item \textbf{The prompt:} the instruction the bots wrote under, where known.
\item \textbf{The model:} the LLM that wrote their posts, where known.
\item \textbf{An operating point:} the TPR at a fixed FPR, and whether the threshold was
  calibrated on separate accounts.
\end{itemize}
These items matter for choosing a detector: at nearly equal AUCs, mBERT catches 42.8\% of
  BotSim-24's bots at 1\% FPR and chatgpt\_roberta 10.2\% (Sect.~\ref{sec:fpr}), and mBERT ranks
  last of the five under a bare continuation but first under the persona prompt
  (Table~\ref{tab:dose}).
We also recommend a simple baseline on the same accounts and splits: it shows what the corpus
  itself makes easy, and so how much a detector adds (Sect.~\ref{sec:baselines}).

\section{Related work}\label{sec:related}

We ask whether current evidence can show how much the text alone contributes to detecting LLM-era
  bots, and relate
  our work to four lines of research: AI-text detection, the bot detectors, audits of their
  corpora, and studies of what a reported metric depends on.

\textit{AI-text detection: we test it on short posts, per account.}
AI-text detectors report high accuracy on long texts such as news articles and essays:
  Binoculars catches over 90\% of ChatGPT-written documents at 0.01\% FPR
  \citep{hans2024binoculars}; commercial detectors such as Pangram and GPTZero report near-zero
  error rates in their own benchmarks \citep{emi2024pangram,adam2026gptzero}, and independent
  evaluations confirm this for Pangram \citep{jabarian2025artificial,russell2025people}.
Benchmarks that vary text length report higher zero-shot accuracy on longer passages
  \citep{bao2024fastdetectgpt,wu2024detectrl,wu2026alignment}, and detectors can fail even on
  long text from models they were not trained on \citep{tufts2025practical}.
On social media posts, MultiSocial \citep{macko2024multisocial} finds that fine-tuned detectors
  work well within its benchmark, but it labels texts, not accounts;
  \citet{dawkins2025detection} find off-the-shelf detectors at most 61\% accurate on tweets
  written by fine-tuned models.
\textbf{We score accounts from one post to fifty}, with four such detectors and one bot
  detector (Sect.~\ref{sec:depth}); Appendix~\ref{app:impl} varies text length on replies, where the
  trained detectors lose at 80 characters and the zero-shot ones do not.

\textit{Detectors: we focus on text alone.}
Recent detectors target LLM-driven bots
  \citep{wang2026tracebot,lu2026sahg,duan2026botdmm,duan2025llmbotguard}.
Their full versions use account attributes, behavioural features or graph structure, so they are
  not designed to score a few posts in isolation.
BotRGCN \citep{feng2021botrgcn}, RGT \citep{feng2022rgt}, BotMoE \citep{liu2023botmoe} and
  SEBot \citep{yang2024sebot} also use account attributes.
Other work studies graph models \citep{li2025botlgt}, influence-operation detection
  \citep{gabriel2023inductive}, fusion of multiple feature types
  \citep{cheng2025cbmte,zhang2026botevo}, account-history features \citep{katyal2026account} and
  TwiBot-22 metadata alone \citep{veit2025comparative}.
\citet{lopezjoya2025dissecting} use profile features and explainable AI to examine misclassification.
\textbf{We examine only content-based detection}, which judges whether an account is a bot from its posts alone.

\textit{The first problem: the corpora.}
Reviews list dataset limitations such as costly labelling, class imbalance and poor transfer
  between corpora \citep{alkathiri2025challenges,rodic2025review}, but neither tests a corpus.
\citet{hays2023simplistic} audited 11 \emph{pre-LLM} corpora and found shallow decision trees near the
  state of the art, with transfer to a held-out corpus no better than chance in most cases.
They show that the corpora are easy; \textbf{we link that ease to how the corpora were collected}.
We audit ten corpora, including those of the \emph{LLM era}, and show that in each LLM-era candidate the
  collection route alone predicts the label.
\citeauthor{hays2023simplistic} also classified which of six human datasets an account came from at
  balanced accuracy 0.43, against a chance level of $1/6$.
We make a similar measurement with a bag of words on Fox8-23's four human sources
  (Sect.~\ref{sec:audit}).

\citet{cresci2025demystifying} warn against training on features used to select or label the data,
  and recommend publishing labelling procedures and testing sensitivity to thresholds and model
  parameters.
They also caution that results from deliberately simple classifiers do not by themselves establish
  the limits of more general bot detectors; we use our bag of words only to show how easy a corpus
  is.
\citet{meng2026navigating} report excluding features used in constructing their Bluesky dataset
  from their classifiers.
\textbf{We measure how well the recorded collection route alone predicts the label}, Bluesky included
  (Table~\ref{tab:route}), and we require one route for both classes (Sect.~\ref{sec:audit}).

Outside this field, a label confounded with how the data were collected is documented as data
  leakage
  \citep{kaufman2012leakage,kapoor2023leakage}, dataset and hospital-source bias
  \citep{torralba2011unbiased,zech2018variable}, and confounding between biological conditions and
  experimental batches \citep{buttner2019kbet}.

\textit{The second problem: what a reported metric depends on.}
Closest to our setting, \citet{trokhymovych2026adversarial} report AUC against the number of
  messages per user on Fox8-23, drawing messages at random and averaging their scores.
We draw the same curve for five detectors on two corpora.
\textbf{We then change what the evaluator chooses}:
  which posts are scored, which messages count, and how post scores are combined
  (Sect.~\ref{sec:depth}, Sect.~\ref{sec:aggregate}).
\citeauthor{trokhymovych2026adversarial}'s sensitivity analysis varies the generating model and access to similar past conversations.
\textbf{We further vary the instruction given to the generator}, and on average their bot detector rises while
  the four AI-text detectors fall (Sect.~\ref{sec:prompt}).

\citet{riverasoto2026attacks} evaluate attacks on machine-text detectors across sample sizes, using
  partial AUC over false-positive rates up to 1\%, and \citet{giroux2025unmasking} quantify
  account-level uncertainty and withhold classifications whose uncertainty intervals cross the
  decision boundary.
None of the 21 detection papers we surveyed quotes a catch rate at a stated false-positive rate
  (Appendix~\ref{app:survey}); \textbf{we report the TPR at a fixed FPR}, at one post and at 50
  (Sect.~\ref{sec:fpr}).

\section{Conclusion}\label{sec:conclusion}
We asked to what extent current benchmark datasets and evaluation practice allow us to determine
  how much the text modality by itself can contribute to detecting LLM-era bots, and found that
  they allow it to almost no extent, for two reasons.
First, no audited corpus with LLM-written bot posts collects bots and humans by one route: in each
  candidate the route alone predicts the label, and a bag of words matches the published results
  on two of the three (Sect.~\ref{sec:baselines}, Sect.~\ref{sec:audit}).
Second, a reported score depends on five design choices in the evaluation pipeline, yet only two
  of 21 surveyed
  papers state every choice that applies to them.
A high AUC can also hide a low catch rate at a low FPR, and none of the 21 papers reports a catch
  rate at a stated FPR (Sect.~\ref{sec:req}).
How well content-based detection works on LLM-era bots therefore remains open: the evidence
  neither supports it nor rules it out.

The evidence, not the detectors, now limits the field.
We therefore call for \emph{corpora of LLM-era bots and humans collected by one route, and
  evaluations that state the five design choices and report an operating point}.
Until then, no platform or regulator can tell from published scores how well a content-based
  detector would work.
Its errors fall on real users: a human account wrongly flagged as a bot may be restricted or
  suspended, a risk to fundamental rights such as freedom of expression that very large platforms
  must assess under Article~34(1)(b) of the DSA \citep{eu2022dsa}; the operating point we ask for
  states how often this happens.
As more bots write with language models, more decisions will rest on content-based detectors, and their
  benchmarks deserve as much care as the innovation of new detectors.

\subsection{Limitations}\label{sec:limits}

\paragraph{Study scope.}
The experiments cover public content-based detectors and a limited set of prompts and models.
We do not test commercial detectors such as Pangram, which the audit of
  \citet{jabarian2025artificial} ranks above open ones.
The audited corpora do not label human accounts that use LLM assistance, so we do not evaluate
  that group separately.
The post-count results use accounts with at least 50 usable posts, so they describe a few posts
  of an established account, not newly created or low-activity accounts
  (Table~\ref{tab:attrition}).
The generated-text experiments measure sensitivity to prompts and models, not detection
  performance on deployed accounts.
Effect sizes and directions may differ for other prompts, models and accounts.

\paragraph{Uncertainty and operating points.}
We estimate uncertainty by resampling within each corpus; in Sect.~\ref{sec:depth}, 95\% AUC
  intervals can be about 0.07 wide, so we do not rank detectors that differ by less.
The operating points in Sect.~\ref{sec:fpr} use the same human accounts to set thresholds and
  measure FPR, without a separate calibration sample.

\paragraph{Limits of the evidence.}
Fox8-23 is the only observed LLM-era botnet among the candidates; BotSim-24 is simulated and
  Masquerade-rebuilt is constructed.
The matched test uses pre-LLM campaigns, and matching on hashtag and day also removes the
  campaigns' real choice of topics, which a detector screening a whole platform could use.
We build no corpus that meets all four criteria, and no current LLM-era corpus can test whether
  the route drives the scores: in each, the route and the class coincide.
Holding out each of Fox8-23's four human sources in turn leaves the bag-of-words AUC at 1.0000
  (Appendix~\ref{app:impl}); this cannot separate the route from the writing either, since all
  four sources predate ChatGPT and none came through the bots' phrase search.
The survey of 21 papers is not meant to be exhaustive, and a second author checked its coding
  but did not code it independently (Appendix~\ref{app:survey}).

\paragraph{Ethical considerations.}
For one evaluation (Sect.~\ref{sec:aggregate}), the human side of the comparison consists of 210
  public posts that we collected from X in 2026, by a keyword search on the topic of the campaign
  and from the replies in the same threads.
We removed all account identifiers, post identifiers and URLs, and we do not retain them.
Only the text of the posts is kept, and the data will not be released.
The bot text that we generated for our experiments was never posted online.

\ifarxiv
\section*{Acknowledgments}
We thank the Media Forensics Hub at Clemson University for sharing the Yard Signs data, and
  Patrick L. Warren for his help throughout this work.
The research leading to these results was funded/co-funded by the European Union (ERC, VIGILIA,
  101142229), the Special Research Fund (BOF) of Ghent University (BOF20/IBF/117), the Flemish
  Government under the ``Onderzoeksprogramma Artifici\"ele Intelligentie (AI) Vlaanderen''
  programme, and the FWO (project no.\ G073924N).
Views and opinions expressed are however those of the author(s) only and do not necessarily
  reflect those of the European Union or the European Research Council Executive Agency.
Neither the European Union nor the granting authority can be held responsible for them.
For the purpose of Open Access the author has applied a CC BY public copyright license to any
  Author Accepted Manuscript version arising from this submission.
\fi

\bibliography{ref}

\appendix

\section{Which corpora each measurement uses}\label{app:which}
Table~\ref{tab:which} lists the paper's measurements and the reason for each choice of corpus.
All ten corpora carry at least one measurement.
Masquerade-23 appears only in the two Masquerade-rebuilt rows: Chirper has no human accounts for
  its bots to be compared against, so everything else about it is described from its paper rather
  than measured (Sect.~\ref{sec:corpora}).
Masquerade-rebuilt is excluded from the post-count and operating-point comparisons because we
  lack the corpus used in existing research and have only its recipe (Appendix~\ref{app:impl}).

For Table~\ref{tab:corpora}, MGTAB, TwiBot-20 and TwiBot-22 each used one crawl and labelled
  the accounts afterwards.
Bluesky is partly LLM-written: 460 of its 4,215 labelled bots are marked as generative.
MGTAB releases embeddings rather than posts; Bluesky releases account labels and their sources.
In Table~\ref{tab:route}, BotSim-24, Masquerade-rebuilt and Twitter IO each use a separate route
  for each class by construction.
Bluesky records what brought each account in, such as a purchase or a community report; eight
  of its nine sources contain only one class.

\begin{table*}[p]\centering\small
\setlength{\tabcolsep}{4pt}
\begin{tabular}{lp{3.5cm}p{4.2cm}p{3.7cm}}
\toprule
Sect. & measurement & corpora & why those \\
\midrule
2.1, 2.2 & separability by a bag of words or a single account attribute & Fox8-23, BotSim-24, MGTAB, TwiBot-20, TwiBot-22, Twitter IO & every corpus that releases both classes \\
2.3 & the correlation between route and label & Fox8-23, BotSim-24, Masquerade-rebuilt, Bluesky, TwiBot-20, Twitter IO & the four that publish how each account was found, and the two whose route is the class by construction \\
3.4, E & the phrase the bots were found by, in older and newer posts & Fox8-23 & one botnet, found by its text \\
E & a bag of words on 25 words & Fox8-23, BotSim-24 & the two with enough accounts on both sides \\
E & mBERT on pre-LLM bots & TwiBot-22, Twitter IO & corpora whose bots predate LLMs \\
2.3 & the route in the vocabulary and the profile & Fox8-23, BotSim-24 & humans from four named studies; generated profiles \\
2.3, H & an exact hashtag-and-day match & Twitter IO & its classes share a rule per post \\
2.2 & Chirper.ai posts against Twitter posts & Masquerade-23, TwiBot-20 & the text contrast Masquerade-rebuilt creates \\
2.2, E & Masquerade-rebuilt built by the detector papers' recipe & Masquerade-23, TwiBot-20 & the task its published scores use \\
3.2, D & accounts available at each $k$ & Fox8-23, BotSim-24, TwiBot-20, TwiBot-22, Twitter IO & every corpus that releases post text on both sides \\
3.2, 3.3 & the $k$-curves and the operating points & Fox8-23, BotSim-24 & the two LLM-era corpora with enough accounts in both classes at every $k$ \\
3.4 & newest $k$ against random $k$ & Fox8-23, BotSim-24 & the $k$-curve cohort; BotSim-24 re-scored on its newest 50 \\
3.4 & mean against median pooling & Fox8-23, BotSim-24 & the $k$-curve cohort, reusing its scores \\
3.4, F & joining posts against averaging scores & Fox8-23, BotSim-24 & the same accounts and 50-post pools \\
3.4 & the payload split & Yard Signs & the one corpus whose payload messages can be told from the rest \\
3.5 & the prompt sweep & BotSim-24 & its posts are the parents, its human replies the comparison \\
3.5 & the model sweep & Fox8-23 & its human tweets are the fixed comparison \\
E & truncation to short text & generated replies and BotSim-24 human replies & both classes answer the same parent posts \\
E & mBERT on another text corpus & MultiSocial & a corpus not used to train this detector \\
4.1 & audit of retained parent context & Fox8-23, BotSim-24, TwiBot-22, CMV, Twitter IO & corpora that record parents; Table~\ref{tab:parent} gives three measured examples \\
H & every scored Twitter IO campaign & Twitter IO & the only family with matched controls \\
E & a bag of words carried across corpora & Fox8-23, BotSim-24 & the two releases with LLM-written bots and humans \\
\bottomrule
\end{tabular}
\caption{Corpus choice follows each measurement's data requirements.
Fox8-23 and BotSim-24 support the post-count and operating-point tests because both release
  LLM-era bot and human text with enough accounts at every tested post count.
Other corpora support the targeted audits and comparisons listed here.}
\label{tab:which}
\end{table*}

\section{Exact values behind Figure~\ref{fig:kcurve}}\label{app:kcurve}
An account is eligible if it has at least 50 messages of 20 characters or more.
We use 50 posts to retain a larger cohort: a cut at 100 would leave 368 of BotSim-24's 737 eligible accounts.
Eligible accounts are capped at 500 per class, leaving 500 bots and 500 humans on Fox8-23 and
  329 and 408 on BotSim-24.
Every value of $k$ uses the same accounts.

Random and recent posts are compared on the same accounts and the same post pool.
From each account we keep the first 50 eligible messages in the order the release stores
  them, and both rules draw from that pool of 50, which is why they coincide at $k=50$.
``$k$ at random'' takes $k$ of the 50 without replacement, averaged over 200 such draws, or over
  2,000 in the cells that pair it with the newest $k$;
  ``the most recent $k$'' sorts the same 50 by timestamp and takes the newest $k$, which
  is one ordering and needs no repetition.
The newest $k$ is therefore the newest within that pool, not within the account's whole
  history: Fox8-23 stores tweets newest first, so its pool is the account's newest 50,
  while BotSim-24 stores posts before comments, so its pool is not a time-ordered slice
  of the account at all.
The separate BotSim-24 recency check uses its newest-post pool, described in
  Appendix~\ref{app:impl}.

An account's $k$ scores are pooled by the mean, and each detector's direction is fixed by
  convention (Appendix~\ref{app:impl}); we do not reverse a score to raise its AUC above chance.

Table~\ref{tab:kcurve} gives random-sample AUCs and, where tested, newest-post AUCs.
The Fox8-23 random-sample values differ from Figure~\ref{fig:kcurve} by at most 0.002 because
  the paired comparison uses 2,000 draws and the figure uses 200.
In Sect.~\ref{sec:aggregate}, the BotSim-24 recency comparison uses the newest-50 block; pooling and
  joining use the first 50 stored posts.
Showing the newest $k$ changes individual Fox8-23 cells by up to 0.19 AUC.
The detector ranking also differs by corpus: chatgpt\_roberta is last of the five on
  Fox8-23 and second on BotSim-24.
The four general AI-text detectors reach at most 0.72 on Fox8-23; chatgpt\_roberta
  ends at 0.350, ranking the classes in the wrong direction.

\begin{table*}[t]\centering\small
\setlength{\tabcolsep}{4pt}
\begin{tabular}{llcccc}
\toprule
       &        & \multicolumn{4}{c}{$k$ at random / the newest $k$ of the 50} \\
\cmidrule(lr){3-6}
corpus & method & $k=1$ & $k=5$ & $k=20$ & $k=50$ \\
\midrule
Fox8-23 (real botnet) & mBERT & 0.671 / 0.705 & 0.811 / 0.782 & 0.936 / 0.920 & 0.971 / 0.971 \\
 & RADAR & 0.595 / 0.408 & 0.589 / 0.455 & 0.581 / 0.493 & 0.545 / 0.545 \\
 & Perplexity & 0.575 / 0.406 & 0.635 / 0.481 & 0.691 / 0.597 & 0.714 / 0.714 \\
 & Binoculars & 0.548 / 0.497 & 0.606 / 0.612 & 0.661 / 0.677 & 0.682 / 0.682 \\
 & chatgpt\_roberta & 0.487 / 0.462 & 0.434 / 0.401 & 0.379 / 0.385 & 0.350 / 0.350 \\
BotSim-24 (simulated) & mBERT & 0.879 & 0.984 & 0.999 & 1.000 \\
 & chatgpt\_roberta & 0.865 & 0.930 & 0.981 & 0.993 \\
 & RADAR & 0.698 & 0.857 & 0.942 & 0.965 \\
 & Perplexity & 0.606 & 0.667 & 0.698 & 0.708 \\
 & Binoculars & 0.482 & 0.464 & 0.454 & 0.453 \\
\midrule
BotSim-24, & mBERT & 0.877 / 0.902 & 0.984 / 0.989 & 0.999 / 0.999 & 1.000 / 1.000 \\
newest 50 & chatgpt\_roberta & 0.817 / 0.819 & 0.895 / 0.906 & 0.970 / 0.974 & 0.988 / 0.988 \\
 & RADAR & 0.646 / 0.670 & 0.823 / 0.848 & 0.928 / 0.925 & 0.962 / 0.962 \\
 & Perplexity & 0.638 / 0.596 & 0.722 / 0.660 & 0.769 / 0.743 & 0.781 / 0.781 \\
 & Binoculars & 0.547 / 0.517 & 0.585 / 0.541 & 0.639 / 0.640 & 0.672 / 0.672 \\
\bottomrule
\end{tabular}
\caption{Post count and post selection change AUC, and detector rankings differ between the real and simulated corpora.
Entries compare random / newest $k$ posts from a fixed pool of 50 per account, with mean-pooled scores.
The first two blocks use release order; Fox8-23 stores newest posts first, while BotSim-24 stores
  submissions before comments.
The final block uses BotSim-24's newest 50 posts.
Random AUCs average 200 draws, or 2,000 where paired with a newest-post value.
mBERT detects bots; chatgpt\_roberta and RADAR are trained AI-text classifiers, while
  Binoculars and Perplexity require no detector training.
Score directions remain fixed; below-chance values are not reversed.}
\label{tab:kcurve}
\end{table*}

\paragraph{Operating-point uncertainty.}
An operating point reads the ROC curve at the stated FPR, interpolating linearly where that rate
  falls between two attainable ones: on Fox8-23, with 500 humans, only the 0.1\% column of
  Table~\ref{tab:op} is interpolated; on BotSim-24, with 408 humans, the 1\% point is.
The operating points average the same 200 per-account post draws as the curves in
  Sect.~\ref{sec:depth}.
In Table~\ref{tab:op}, Fox8-23's 500 humans make FPR advance in steps of 0.2\%; a 1\% FPR
  corresponds to five human accounts.
At 1\% FPR, the min--max TPR spread across post draws is 0.008 to 0.114 at one post and zero
  at 50 posts.
Resampling accounts within each class gives mBERT TPR ranges of 4.4--13.6\% at one post and
  15.8--56.6\% at 50.
These are empirical ROC estimates without a separate threshold-calibration sample.

\begin{table}[t]\centering\small
\setlength{\tabcolsep}{2.5pt}
\begin{tabular}{@{}lrrrrr@{}}
\toprule
 & & \multicolumn{4}{c}{TPR (\%) at the FPR below} \\
\cmidrule(lr){3-6}
detector & AUC & 0.1\% & 1\% & 5\% & 10\% \\
\midrule
\multicolumn{6}{l}{$k=1$ post per account} \\
mBERT & 0.670 & 2.5 & 8.5 & 19.2 & 27.7 \\
RADAR & 0.594 & 0.1 & 1.1 & 6.1 & 14.0 \\
Perplexity & 0.576 & 0.0 & 0.1 & 3.9 & 12.4 \\
Binoculars & 0.546 & 0.7 & 1.4 & 5.4 & 10.7 \\
chatgpt\_roberta & 0.488 & 0.1 & 0.5 & 2.0 & 4.4 \\
\midrule
\multicolumn{6}{l}{$k=50$ posts per account} \\
mBERT & 0.971 & 5.2 & 27.2 & 84.2 & 96.0 \\
RADAR & 0.545 & 0.0 & 0.0 & 0.6 & 3.4 \\
Perplexity & 0.714 & 0.0 & 0.0 & 0.8 & 8.0 \\
Binoculars & 0.682 & 0.0 & 0.0 & 0.4 & 1.4 \\
chatgpt\_roberta & 0.350 & 0.0 & 0.0 & 0.0 & 0.0 \\
\bottomrule
\end{tabular}
\caption{High AUC can leave most bots undetected at a low false-positive rate.
On Fox8-23, mBERT reaches AUC 0.971 with 50 posts but catches only 27.2\% of bots at 1\% FPR.
TPR is the percentage of bots caught; FPR is the percentage of humans wrongly flagged.
Values average 200 per-account post draws at each $k$; operating points use empirical ROC curves
  without separate threshold calibration.
With 500 humans, the 0.1\% FPR column requires interpolation; the others are directly attainable.}
\label{tab:op}
\end{table}

\begin{table*}[t]\centering
\small\setlength{\tabcolsep}{4pt}
\begin{tabular}{l cc r cc r cc r}
\toprule
 & \multicolumn{3}{c}{which posts are scored} & \multicolumn{3}{c}{how post scores are combined}
 & \multicolumn{3}{c}{which messages count} \\
\cmidrule(lr){2-4}\cmidrule(lr){5-7}\cmidrule(lr){8-10}
 & \multicolumn{3}{c}{Fox8-23, $k=1$} & \multicolumn{3}{c}{Fox8-23, $k=50$}
 & \multicolumn{3}{c}{Yard Signs, per message} \\
detector & random & newest & $\Delta$ & mean & median & $\Delta$ & all & payload & $\Delta$ \\
\midrule
mBERT                      & 0.671 & 0.705 & $+0.034$ & 0.971 & 0.950 & $\mathbf{-0.020}$ & 0.806 & 0.899 & $\mathbf{+0.093}$ \\
chatgpt\_roberta  & 0.487 & 0.462 & $-0.026$ & 0.350 & 0.461 & $\mathbf{+0.111}$ & 0.762 & 0.673 & $\mathbf{-0.088}$ \\
RADAR                      & 0.595 & 0.408 & $\mathbf{-0.187}$ & 0.545 & 0.782 & $\mathbf{+0.237}$ & 0.690 & 0.473 & $\mathbf{-0.217}$ \\
Binoculars                 & 0.548 & 0.497 & $\mathbf{-0.051}$ & 0.682 & 0.631 & $\mathbf{-0.051}$ & 0.698 & 0.433 & $\mathbf{-0.265}$ \\
Perplexity                 & 0.575 & 0.406 & $\mathbf{-0.168}$ & 0.714 & 0.718 & $+0.003$ & 0.682 & 0.373 & $\mathbf{-0.309}$ \\
\bottomrule
\end{tabular}
\caption{The same evaluation change can raise one detector's AUC and lower another's.
Fox8-23 compares newest versus random posts ($k=1$) and median versus mean scores ($k=50$);
  Yard Signs compares campaign payload with all messages, per message.
$\Delta$ is alternative minus baseline, computed from unrounded AUCs.
Each detector keeps its published score direction.
Bold differences pass the block's check: a paired-account bootstrap interval excludes zero
  for selection and pooling, or the message-level AUC intervals do not overlap for payload.
The checks differ from Figure~\ref{fig:choices}; details follow below.}
\label{tab:evalchoices}
\end{table*}

\paragraph{Uncertainty checks for evaluation choices.}
Table~\ref{tab:evalchoices} uses a paired bootstrap over accounts with 2,000 resamples for
  post selection and pooling, and non-overlapping message-bootstrap AUC intervals for payload.
The account bootstrap for post selection is wider than the spread of 2,000 random post draws
  used in Figure~\ref{fig:choices}(a); mBERT's $+0.034$ is therefore plain in the table but
  filled in the figure.
Figure~\ref{fig:choices}(c) also requires the sign to hold under all three separators
  (Appendix~\ref{app:concat}); panel (b) jointly resamples messages to preserve the shared human
  sample and overlapping bot messages (Appendix~\ref{app:impl}).
Panel (d) averages eight cells, two generators by four full instructions, and resamples parent
  posts (Appendix~\ref{app:prompts}).
The fifth choice, the generating model, has no single before-and-after comparison and appears
  in Table~\ref{tab:lenmatch}.

\section{The 21 papers, and what each one reports}\label{app:survey}
Sect.~\ref{sec:fpr} reports that none of the surveyed papers gives a catch rate at a stated FPR, and
  Sect.~\ref{sec:req} that a score depends on five choices.
Table~\ref{tab:survey} is that survey.
The survey includes every paper in our reading with an available full text and a detection result.
We checked the Twitter IO, CMV and Yard Signs papers and excluded them because they release
  corpora without running a detector.
Masquerade-23 is included: besides releasing a corpus, it runs two existing detectors on it and
  reports their F1.

The first four columns record metric names found anywhere in the full text, including related
  work, rather than only metrics reported in the paper's own experiments.
The next five record whether the paper states each choice for its main account-level detection
  experiment, in its own text: a tick where it does, a circle where it gives only part of the
  choice (for which posts, the number but not the selection rule, or the reverse), a dash where
  the choice does not arise (no post text is read, or the bots are real accounts, so no prompt or
  model wrote their posts), and a blank where it does not.
Every tick and circle is backed by a quoted sentence in the released survey file.
Two papers state every choice that applies to them, and five state none.
The last column checks for a recall or true-positive figure quoted at a named false-positive rate.
Every paper names at least one metric. A full-text search for such a figure, with every match read
  in context, finds none.

\paragraph{How the papers were coded.}
The survey is not meant to be exhaustive: it covers the papers in our reading, found while auditing
  the corpora (Appendix~\ref{app:search}), and its counts describe these papers only.
The metric columns and the last column come from a regular-expression search of each full text;
  a metric named anywhere is ticked, so these columns over-count what a paper reports itself.
One author coded the five choice columns for each paper's main account-level experiment under a
  written rubric, with a language-model agent extracting candidate quotes; every tick or circle
  carries a verbatim quote with its section or page.
All 52 quoted pieces were matched automatically against the source text, and five papers were
  checked again by hand.
A second author checked the coding afterwards, but no one coded the papers independently, so we
  report no inter-coder agreement.
The rubric, the coded file and the scripts are released with our code.

\begin{table*}[t]\centering\scriptsize
\setlength{\tabcolsep}{3.5pt}
\begin{tabular}{lcccc@{\hskip 10pt}ccccc@{\hskip 10pt}c}
\toprule
& \multicolumn{4}{c}{names this metric} & \multicolumn{5}{c}{states this choice} & catch rate \\
\cmidrule(lr){2-5}\cmidrule(lr){6-10}
paper & AUC & F1 & acc. & P/R & which posts & which messages & combined & prompt & model & at a stated FPR \\
\midrule
\citet{wang2026tracebot} & \checkmark & \checkmark & \checkmark & \checkmark & \checkmark &  & \checkmark &  &  &  \\
\citet{lu2026sahg} & \checkmark & \checkmark & \checkmark & \checkmark & -- & -- & -- &  &  &  \\
\citet{duan2026botdmm} &  & \checkmark & \checkmark &  & $\circ$ &  & \checkmark &  &  &  \\
\citet{duan2025llmbotguard} &  & \checkmark & \checkmark & \checkmark & \checkmark &  & \checkmark &  &  &  \\
\citet{li2025botlgt} &  & \checkmark & \checkmark & \checkmark &  &  & \checkmark & -- & -- &  \\
\citet{cheng2025cbmte} & \checkmark & \checkmark & \checkmark & \checkmark &  & \checkmark & \checkmark & -- & -- &  \\
\citet{zhang2026botevo} &  & \checkmark & \checkmark & \checkmark & $\circ$ &  & \checkmark &  &  &  \\
\citet{katyal2026account} & \checkmark & \checkmark & \checkmark & \checkmark & $\circ$ &  & -- & -- & -- &  \\
\citet{trokhymovych2026adversarial} & \checkmark &  & \checkmark &  & \checkmark & \checkmark & \checkmark & \checkmark & \checkmark &  \\
\citet{veit2025comparative} &  & \checkmark & \checkmark & \checkmark & \checkmark & \checkmark &  & -- & -- &  \\
\citet{giroux2025unmasking} & \checkmark & \checkmark & \checkmark & \checkmark &  &  & \checkmark & -- & -- &  \\
\citet{gabriel2023inductive} & \checkmark & \checkmark &  &  & -- & -- & -- & -- & -- &  \\
\citet{riverasoto2026attacks} & \checkmark &  &  &  & $\circ$ & \checkmark & \checkmark & \checkmark & \checkmark &  \\
\citet{yang2024anatomy} &  & \checkmark & \checkmark & \checkmark & \checkmark & \checkmark & \checkmark & -- & -- &  \\
\citet{qiao2025botsim} &  & \checkmark & \checkmark &  &  &  &  & \checkmark & \checkmark &  \\
\citet{meng2026navigating} &  & \checkmark & \checkmark & \checkmark & \checkmark &  & \checkmark &  &  &  \\
\citet{hays2023simplistic} &  & \checkmark & \checkmark & \checkmark &  &  & \checkmark & -- & -- &  \\
\citet{feng2021twibot20} &  & \checkmark & \checkmark &  & $\circ$ &  &  & -- & -- &  \\
\citet{feng2022twibot22} & \checkmark & \checkmark & \checkmark & \checkmark & $\circ$ &  &  & -- & -- &  \\
\citet{shi2023mgtab} &  & \checkmark & \checkmark &  & \checkmark &  & \checkmark & -- & -- &  \\
\citet{li2025masquerade} &  & \checkmark &  &  &  &  &  &  & \checkmark &  \\
\midrule
21 papers & 9 & 19 & 18 & 13 & 7 & 5 & 13 & 3 & 4 & 0 \\
\bottomrule
\end{tabular}
\caption{Of 21 detection papers, two state every evaluation choice that applies to them, and none
  reports a bot catch rate at a stated false-positive rate (FPR).
Ticks in the first four columns record metric names anywhere in the full text, including related work.
In the five choice columns, a tick means the paper states the choice for its main account-level
  experiment, a circle that it states part of it, a dash that the choice does not arise for that
  paper, and a blank that it is not stated.
The last column requires an explicit catch-rate/FPR pair.
Acc. denotes accuracy; P/R denotes precision/recall.}
\label{tab:survey}
\end{table*}

\section{How many accounts each corpus can support at each $k$}\label{app:attrition}
Each point on a curve needs enough accounts in both classes, whose counts decline at different
  rates as $k$ rises.
For Fox8-23, BotSim-24 and the extracted TwiBot-22 and IO subsets, a message counts as usable at 20 characters after leading mentions and URLs are removed and edge whitespace is stripped.
TwiBot-20 uses whitespace normalisation only. An account counts at $k$ if it has at least $k$ usable messages.
The counts below show which cohorts have enough accounts at each $k$.
Sect.~\ref{sec:depth} keeps the accounts fixed across $k$ by using those eligible at 50 posts.
Twenty accounts per class is an eligibility floor, not a guarantee of a precise estimate; the account bootstrap quantifies uncertainty for the reported curve cohorts.
Masquerade-23, Yard Signs and CMV lack human accounts, Bluesky lacks posts, and MGTAB releases
  embeddings rather than text, so they are absent from Table~\ref{tab:attrition}.
TwiBot-20 has enough accounts at every $k$, but its bots predate LLMs, so we do not use it for
  the LLM-era detector curves.
\begin{table*}[t]\centering\small
\begin{tabular}{lcccc}
\toprule
corpus & $k=1$ & $k=5$ & $k=20$ & $k=50$ \\
\midrule
Fox8-23          & 1140/1138 & 1134/1131 & 1100/1123 & 1066/1107 \\
BotSim-24        & 1000/1906 &  841/1537 &  496/886  &  329/408 \\
TwiBot-20        & 6555/5179 & 6304/5050 & 5955/4854 & 5615/4729 \\
TwiBot-22        &  715/5953 &  421/4629 &  230/3384 &  138/2392 \\
IO Russia\_1     &   64/3269 &   62/2458 &   58/1431 &   50/776 \\
IO Ghana/Nigeria &   56/820  &   53/434  &   41/150  &   34/47 \\
IO Iran\_5       &   24/840  &   23/456  &   22/139  &   11/35 \\
\bottomrule
\end{tabular}
\caption{All listed cohorts except Iran\_5 meet the 20-accounts-per-class floor at 50 posts.
Entries count bot / human accounts with at least $k$ usable messages; every cohort clears the
  floor through $k=20$.
The detector curves use fixed cohorts of Fox8-23 and BotSim-24 accounts with at least 50 posts.
TwiBot-22 is the English non-self-reply extract; each Twitter IO row uses its own controls and
  only the first four release shards.}
\label{tab:attrition}
\end{table*}

\section{Implementation details}\label{app:impl}
\paragraph{Detectors.}
mBERT is the released checkpoint of \citet{trokhymovych2026adversarial}
  (\texttt{trokhymovych/mbert-ai-bot-detector}), a multilingual BERT classifier, used as released.
Its training data come from the authors' own generation pipeline; they use Fox8-23 only as an
  independent benchmark, and BotSim-24 is not part of their data.
chatgpt\_roberta and RADAR (\texttt{TrustSafeAI/RADAR-Vicuna-7B}) are trained
  AI-text classifiers; Binoculars and GPT-2 Perplexity are training-free.
chatgpt\_roberta was fine-tuned on HC3 and RADAR on WebText documents and their completions by a
  language model \citep{hu2023radar}, so neither saw Fox8-23 or BotSim-24.
Each detector reads text up to its context window: 512 tokens for mBERT,
  chatgpt\_roberta and RADAR; 2,048 for Binoculars, which uses a Falcon-7b pair; and
  1,024 for GPT-2 Perplexity.
No post in either corpus reaches 2,048 tokens, so Binoculars reads every post whole.
The separate instruction experiment uses 512 tokens for all five detectors.

Each detector's score direction is fixed by what the score means, never by which way it separates
  better on our data, so no cell is flipped to keep it above 0.5.
mBERT, chatgpt\_roberta and RADAR are read at their own published AI or bot class
  probability.
Our Binoculars implementation negates its ratio so that higher means more machine-like, and checks that direction on a fixed reference pair.
Its inversion on BotSim-24 is therefore not a sign error.
For GPT-2 Perplexity, our score is negated negative log-likelihood, following the convention that
  machine text is less surprising to the model.
An AUC below 0.5 therefore means that the detector ranks human text as more machine-like than
  bot text on this corpus.

Binoculars falls below chance on BotSim-24 although Perplexity alone separates the classes there,
  at up to 0.711 across post counts.
Binoculars divides perplexity by cross-perplexity; the two move together here, reducing the
  separation in the ratio.

\paragraph{Checks on pre-LLM corpora.}
Our tests of mBERT, the released detector of \citet{trokhymovych2026adversarial}, give AUC 0.50
  on TwiBot-22 and 0.58 on one Twitter IO campaign.

\paragraph{Supplementary text-level checks.}
These checks examine sensitivity to text length and transfer at the post level.
The truncation ladder takes the generated replies of Appendix~\ref{app:prompts} and their 500 human
  replies and cuts every text, generated and human alike, to 40, 80, 160 and 320 characters at a word
  boundary, leaving the full text as a fifth rung.
All 2,979 generated replies form one class, whichever model and instruction produced them.
At each length, we match the two classes in character bins; length alone then scores 0.48 to
  0.51.
Each cell is the mean of 20 matching draws, with 469 to 500 texts per class.

At 80 characters the five detectors score 0.713 (mBERT), 0.651 (chatgpt\_roberta), 0.551
  (RADAR), 0.730 (Binoculars) and 0.688 (Perplexity); uncut they score 0.895, 0.699, 0.637, 0.736
  and 0.667.
The three trained detectors score lower at 80 characters than uncut, mBERT by the most.
The two that need no training do not: across the five rungs Binoculars stays between 0.708 and 0.747
  and Perplexity between 0.667 and 0.701, with no gain on the full text over the 80-character texts.

MultiSocial \citep{macko2024multisocial} is a multi-platform corpus of human and machine-written
  posts.
We score its 140,888 test texts with mBERT as released, divide them into ten groups by character
  length, and compute an AUC in each decile: 0.555, 0.560, 0.556, 0.552, 0.498, 0.448, 0.459, 0.467,
  0.527 and 0.732, so the four deciles running from 65 to 188 characters sit below chance.
Text length alone scores 0.664 on the same texts.

\paragraph{The model sweep, with length matching.}\label{app:lenmatch}
The models differ in both wording and post length.
Fox8-23's human tweets have a median of 105.5 characters; the seven models' posts have medians
  from 116 to 301.5.
A classifier given nothing but the character count separates the two classes at 0.746 to
  0.9998 AUC, so much of what the detector could be reading here is length.
Repeating the measurement on a length-matched subsample, binning by 30 characters and keeping as
  many from each side of every bin as the thinner side allows, narrows the spread from 0.160 to
  0.100 over the six that can be matched, against 0.161 over all seven unmatched.
Matching in 30-character bins only partly controls length: character count still separates the
  matched classes at 0.538 to 0.746, against 0.746 to 0.9998 unmatched.
Wider 80-character bins retain all seven generators but leave length-only AUCs of 0.749 to 0.993.
Length is part of how each model writes, and matching changes the samples being compared.
The matched spread is therefore neither a corrected estimate nor a formal lower bound.

\begin{table*}[t]\centering\small
\begin{tabular}{lcccc}
\toprule
generator & AUC & length alone & AUC, length matched & matched posts per side \\
\midrule
Llama-3.3-70B     & 0.786 & 0.994  & 0.841 & 28 \\
Claude (unversioned)   & 0.794 & 0.966  & 0.863 & 58 \\
Kimi              & 0.845 & 0.746  & 0.839 & 252 \\
Qwen2.5-7B        & 0.872 & 0.945  & 0.845 & 66 \\
Phi-3-mini        & 0.945 & 0.946  & 0.882 & 64 \\
Qwen2.5-72B       & 0.946 & 0.989  & 0.940 & 32 \\
Mistral-7B        & 0.948 & 0.9998 & ---   & 0 \\
\bottomrule
\end{tabular}
\caption{Generator choice changes mBERT's AUC; length matching narrows but does not remove the spread.
Seven models generate posts under one prompt, compared with 400 human Fox8-23 tweets.
``AUC'' is unmatched; ``length alone'' uses only character count.
Matched samples balance the classes within 30-character
  bins, retaining the reported number of posts per side.
Mistral-7B has no bin with at least two posts per class and cannot be matched.}
\label{tab:lenmatch}
\end{table*}

\paragraph{Pooling.}
The post-count curves in Figure~\ref{fig:kcurve} and Table~\ref{tab:kcurve} use mean pooling
  for all five detectors.
The median is reported alongside it for every detector and every $k$ in the released output.
At $k=50$ on Fox8-23 it gains RADAR 0.237 and chatgpt\_roberta 0.111 and costs Binoculars
  0.051; on BotSim-24 it costs RADAR 0.067, and on both corpora the two rules agree for Perplexity to
  within 0.006.
One possible explanation of RADAR's gain is its skew toward low per-post scores: a few very low
  posts pull an account's mean down but leave its median almost unchanged.
Both rules are computed with each detector's direction fixed by the convention above, which matters
  for the two detectors that separate below 0.5: folding them to whichever direction separates better
  reverses the sign of the pooling effect on chatgpt\_roberta.

\paragraph{The simple baseline.}
Where the tables say ``bag of words'' the model is TF-IDF over the account's own posts with
  a minimum document frequency of two, followed by logistic regression, scored out of fold
  under five-fold cross-validation.
The whole pipeline is fitted inside each training fold, and no two accounts share a document.
The Fox8-23 and BotSim-24 bot-versus-human runs join each account's 50 messages;
  Appendix~\ref{app:io} gives the separate Twitter IO settings.
The human-source comparisons on Fox8-23 join 20 messages, so these two analyses do not use the
  same amount of text.

Masquerade-rebuilt is scored on the text contrast it creates, Chirper.ai posts against TwiBot-20's
  human accounts, with 5,158 accounts per class.

We report the bag-of-words result as AUC everywhere except Sect.~\ref{sec:baselines}, where we
  also compute F1 to compare with published F1 scores.
The papers do not state their F1 thresholds; the released TRACE-Bot and BotDMM code takes the
  more probable class, a cut at 0.5, which we also use.
In the 50-message condition, any threshold between the two classes gives the same result:
  the out-of-fold scores do not overlap,
  the lowest bot scoring 0.737 against the highest human 0.471 on Fox8-23 and 0.704 against 0.240
  on BotSim-24, so the AUC is exactly 1 and every threshold between them gives the same F1.
The bag of words also needs little text: 20 randomly selected posts concatenated and then
  truncated to 25 words in total still give F1 0.866 on Fox8-23 and 0.897 on BotSim-24.
This truncated condition does overlap, and its F1 does depend on the cut.

\paragraph{The attribute baseline.}
A single account attribute uses the same five-fold procedure on one feature, so its direction is
  learned on the training folds rather than chosen with the labels.
The attribute itself is picked by whichever scores best, and the shuffled-label null repeats
  that choice, which is why those nulls sit slightly above 0.5.
For each pair of Fox8-23's human sources, we choose the best of seven attributes, such as the
  follower count or the length of the bio.
On BotSim-24 the best attribute is whether the account has a bio, a non-empty profile
  description: all 1,000 generated accounts have one, against 278 of the 1,907 human accounts
  (14.6\%).

Twitter IO is scored one campaign at a time, each with whichever attribute separates its own
  accounts best.
Of its 27 campaigns, 25 have at least 20 accounts on each side and can be scored.
Creation date gives the highest AUC in 21 of those 25; Table~\ref{tab:corpora} gives the
  range of the best attribute's AUC across the scored campaigns.

\paragraph{Masquerade-rebuilt built as the detector papers describe it.}
Table~\ref{tab:corpora} scores Masquerade-rebuilt as the text contrast it creates.
Its published scores are for a different task: BotDMM, LLM-BotGuard and BotEvo classify humans,
  TwiBot-20's traditional bots and LLM-driven bots.
To compare on that task, we built the corpus as BotDMM and LLM-BotGuard describe it, with our own
  draws where they are silent, and scored the same bag of words (Table~\ref{tab:masquerade}).
Against humans, the LLM-driven bots separate at F1 0.9900, as on Fox8-23 and BotSim-24.
On the three-way task the same model reaches macro F1 0.8194, below the published 0.89 to 0.94.
What it separates less well is TwiBot-20's traditional bots from its humans (all bots against
  humans, AUC 0.8976), the same difficulty as Table~\ref{tab:corpora}'s TwiBot-20 row.
Table~\ref{tab:corpora}'s attribute cell reads ``accounts are TwiBot-20's'' for the same reason:
  the LLM-driven accounts are TwiBot-20 bot accounts with replaced text.
Under the BotDMM recipe and on Table~\ref{tab:corpora}'s fields, the followers/friends ratio
  separates them from humans at
  0.7495, against 0.7485 for all of TwiBot-20's bots, and no account count separates them from the
  traditional bots (0.48 to 0.51).

\begin{table*}[t]\centering\small
\setlength{\tabcolsep}{4pt}
\begin{tabular}{llcccccc}
\toprule
construction & task and split & accuracy & macro F1 & weighted F1 & MCC & AUC & F1 \\
\midrule
BotDMM recipe & three-way, 70/20/10 test & 0.8115 & 0.8194 & 0.8089 & 0.7084 & & \\
 & three-way, five-fold CV & 0.8150 & 0.8227 & 0.8117 & 0.7141 & & \\
 & LLM-driven bots vs humans, 70/20/10 test & 0.9806 & & & & 0.9991 & 0.9730 \\
 & LLM-driven bots vs humans, five-fold CV & 0.9927 & & & & 0.9995 & 0.9900 \\
 & all bots vs humans, 70/20/10 test & 0.8014 & & & & 0.8939 & 0.8151 \\
 & all bots vs humans, five-fold CV & 0.8082 & & & & 0.8976 & 0.8219 \\
\addlinespace
LLM-BotGuard recipe & three-way, 70/20/10 test & 0.8191 & 0.8024 & 0.8108 & 0.7224 & & \\
 & three-way, five-fold CV & 0.8316 & 0.8179 & 0.8251 & 0.7410 & & \\
 & LLM-driven bots vs humans, 70/20/10 test & 0.9886 & & & & 0.9994 & 0.9857 \\
 & LLM-driven bots vs humans, five-fold CV & 0.9926 & & & & 0.9996 & 0.9907 \\
 & all bots vs humans, 70/20/10 test & 0.8132 & & & & 0.9068 & 0.8228 \\
 & all bots vs humans, five-fold CV & 0.8238 & & & & 0.9103 & 0.8342 \\
\midrule
published, BotDMM & three-way & 0.9542 & 0.9362 & & 0.9025 & & \\
published, LLM-BotGuard & three-way & 0.8850 & 0.8851 & & 0.8212 & & \\
published, LLM-BotGuard & bots vs humans & 0.8817 & & & & & \\
published, BotEvo & three-way & & 0.8930 & & & & \\
\bottomrule
\end{tabular}
\caption{Built by the detector papers' recipe, Masquerade-rebuilt still lets a bag of words
  separate LLM-driven bots from humans, but the bag of words falls below the published three-way scores.
BotDMM replaces the tweets and profile description of 3,000 TwiBot-20 bot accounts with those of a
  Masquerade-23 (Chirper.ai) account and relabels them LLM-driven; LLM-BotGuard replaces the tweets of 3,500;
  BotEvo follows BotDMM.
The papers do not state which accounts were drawn, how much of a timeline is replaced, or which F1
  average is printed, so our rows are our own draws under their stated recipe, not their files.
Our rows use TF-IDF over an account's words and logistic regression, fitted on the 70\% split and
  scored on the 10\% test split, or scored out of fold under five-fold cross-validation; the last
  column is the bot class's F1 at a 0.5 cut.
The published rows are the papers' full models on their own draws.}
\label{tab:masquerade}
\end{table*}

\paragraph{Position in the window, and why it is not contiguity.}
We compare three selection rules at each $k$, reusing the same per-message scores: $k$ drawn at
  random, the $k$ most recent, and a consecutive block of $k$ starting at a random point.
A consecutive block differs from a random sample by at most 0.013 AUC, while the newest $k$
  differs by up to 0.187.
Both random rules use 2,000 repetitions, sampling each account independently; the newest arm is
  deterministic.

The Fox8-23 bots' scores drift with recency inside the 50-post window, and BotSim-24's barely do.
Within each account we correlate a post's recency rank, 0 for the newest, with its score in the
  paper's direction, then average that rank correlation over the accounts of a class.
For Fox8-23's bots it is $+0.14$ for RADAR and $+0.14$ for Perplexity, so their older posts score
  more machine-like than their newer ones, and within $\pm 0.02$ for the other three detectors.
For Fox8-23's humans and both classes of BotSim-24, every detector stays within $\pm 0.04$.
The intervals come from 1,000 account resamples; those of RADAR and Perplexity on Fox8-23's bots
  lie above 0.12.

One possible explanation is the phrase used to find the Fox8-23 bots.
It occurs 192 times in the older half of a timeline and 99 times in the newer half, so a random
  sample includes it more often than the newest posts do.
Two facts limit this explanation: the phrase appears in only 275 of the 1,088 bot accounts with
  50 messages, counted before the 20-character filter in Appendix~\ref{app:attrition}, and mBERT
  moves in the opposite direction to RADAR and Perplexity.
The phrase alone therefore does not explain the full result: the drift is measured, but its
  cause is not.

Both releases timestamp every message, so we sort by timestamp to select the newest $k$.
Fox8-23 stores tweets newest first, and using file order gives the same AUC in all 20 cells.
BotSim-24 stores submissions before comments.
Its accounts have a median of 99 eligible messages; the first 50 stored messages overlap the
  newest 50 by a median of 12, at a median recency rank of 68.5.
Only 11 of its 737 accounts have a stored pool that is also their newest 50.
Sorting this stored pool by timestamp changes the message mix: comments are 43.2\% of the pool
  but 20.6\% of the newest post.
Submissions and comments also differ in mBERT score, 0.523 against 0.377, and median length,
  100 characters against 241.
The gap from that pool, up to 0.119, therefore combines recency and message-type differences.

For the BotSim-24 recency comparison, we score a second pool of each account's newest 50 eligible
  messages: 36,850 messages through the same five detectors with the same settings and batches.
Re-scoring five accounts from the first pool reproduces their scores exactly.
In the new pool, the type mix barely moves, from 65.2\% comments to 60.5\% in the newest post,
  and the largest gap is 0.061.
Sect.~\ref{sec:aggregate} uses this pool only for the BotSim-24 recency comparison; its pooling and
  joining results, like Sect.~\ref{sec:depth} and Sect.~\ref{sec:fpr}, use the first pool.
The newest $k$ is relative to the time of capture, around the accounts' suspension for Fox8-23,
  and every comparison is within a 50-message pool rather than the account's entire history.

\paragraph{The payload split.}
Sect.~\ref{sec:aggregate} compares payload messages with a random sample of all messages from the
  same campaign accounts; the random sample can also contain payload.
A message counts as payload if it matches ``pandemic treaty'', ``WHO treaty'' or ``WHO pandemic'',
  the campaign's topic.
The comparison is bot against human throughout, with the human side held fixed: 210 human
  messages we collected in 2026, by the campaign's treaty keywords and from replies in the same
  threads.
Of the collected human messages, 45\% are on the campaign's topic, against 1.4\% of a random sample
  of the bot messages (1.3\% of all of them, Sect.~\ref{sec:aggregate}), so restricting the bots to payload also brings their topic closer to the
  human side's.
They are scored first against a random sample of the campaign's bot messages, 3,986 of 4,000 drawn
  that are at least three words long, and then against all 1,706 that carry its own topic.
Both bot sets have a median length of 26 words; this does not imply that their full length
  distributions are the same.

Figure~\ref{fig:choices}(b) gives a 95\% percentile interval for the AUC difference from 2,000
  joint bootstrap resamples (seed 0).
Each resample draws the human messages and the union of observed bot messages separately, with
  replacement and their original stratum sizes.
A message retains its condition membership and fixed detector scores, so the same human draw
  enters both AUCs and a bot message present in both conditions has the same multiplicity in both.
The bot count within each condition can vary across resamples.
These intervals describe message-level uncertainty conditional on the observed samples and do
  not account for dependence among messages from the same account.

\begin{table*}[t]\centering\small
\setlength{\tabcolsep}{3pt}
\begin{tabular}{@{}p{.17\linewidth}p{.77\linewidth}@{}}
\toprule
corpus & retained context \\
\midrule
BotSim-24 & 30,550 of 31,012 bot comments have their root submission in the release (98.5\%); 98.9\% of retained roots are human-authored \\
Fox8-23 & 2,452 of 73,637 bot replies have immediate-parent text in the released timelines \\
TwiBot-22 & 26,179 bot replies with parent text in the English non-self-reply extract, with both texts at least 40 characters \\
\bottomrule
\end{tabular}
\caption{Released reply context provides data for studying detection beyond isolated posts.
The audit counts bot comments linked to root submissions in BotSim-24, bot replies with
  immediate-parent text in Fox8-23, and filtered reply--parent pairs in TwiBot-22.
These are different counting units, so the fractions are not directly comparable.}
\label{tab:parent}
\end{table*}

\paragraph{The Fox8-23 bag of words without the self-revealing phrases.}
The phrases are ``as an AI language model'' and seven variants, such as ``I'm an AI'',
  ``OpenAI'' and ``ChatGPT''; no human account in the cohort uses any of them.
On the same 500 bots and 500 humans, deleting the phrases from every message leaves AUC and F1 at
  1.0000.
Dropping the accounts whose 50 scored messages contain one keeps 222 bots, and the scores stay at
  1.0000.
Dropping those whose full released history contains one keeps 31 bots; AUC stays at 1.0000, and
  against 31 humans drawn at random, 100 times, F1 averages 0.9989.
Shuffled labels give 0.47 to 0.51 in the first three runs.

\paragraph{Holding out one human source.}
On the same 500 bots and 500 humans, we fit the bag of words on three of Fox8-23's four human
  sources and three quarters of the bots, then score the other bots against the held-out source,
  for each source and five random bot splits.
AUC and F1 are 1.0000 in all 20 runs.
Under shuffled training labels the same design averages 0.63 (0.34 to 0.86), above 0.5 because
  the test humans come from a source unseen in training.

\paragraph{A bag of words fitted on one corpus and scored on the other.}
The transfer results use the $k$-curve cohorts, 500 bots and 500 humans for
  Fox8-23 and 329 and 408 for BotSim-24, 50 messages each joined into one document.
The bag of words is fitted on every account of one corpus and scored on every account of the other,
  so no test account is seen in training and no cross-validation is needed.
Fitted on Fox8-23 it scores 0.998 on BotSim-24, and fitted on BotSim-24 it scores 0.890 on Fox8-23;
  resampling the scored accounts 1,000 times puts these between 0.996 and 1.000 and between 0.869
  and 0.909.
Deleting ``as an AI language model'' from both corpora changes neither.
Document length alone gives 0.781 and 0.744, and training on shuffled labels 0.51 and 0.49.
Both sets of bots were written by OpenAI models, which may explain part of this transfer.
In both corpora the humans were also gathered apart from the bots, so these transfer scores do not
  separate shared writing features from collection differences.

\section{Joining the posts instead of pooling their scores}\label{app:concat}
We join each account's 50 posts with a single space and truncate the document at the model's
  context window, including a partial final post where needed.
Both conditions start from the same 50 posts; a detector whose window is shorter than the document
  reads only its start (the ``read'' column of Table~\ref{tab:concat}).
Figure~\ref{fig:choices}(c) draws the BotSim-24 rows with 95\% intervals from a paired
  bootstrap over accounts, 2,000 resamples; a marker is filled where the interval excludes zero and the
  sign holds under all three separators below.

As a check, joining one post must reproduce its per-post score; it does, to
  $1.6\times10^{-6}$ or better for the four detectors scored in one batch.
Binoculars cannot match exactly, because it is scored per account in batches of eight and a single
  document changes the padded width under \texttt{bfloat16}; its per-message agreement is
  $1.5\times10^{-2}$, inside the $3.3\times10^{-2}$ spread that batching alone produces, and the
  account-level AUC agrees to 0.001.

\begin{table*}[t]\centering\small
\begin{tabular}{llrrrr}
\toprule
detector & corpus & mean & joined & $\Delta$ & read \\
\midrule
Binoculars                & BotSim-24 & 0.453 & 0.894 & $\mathbf{+0.441}$ & 100\% \\
Perplexity                & Fox8-23   & 0.714 & 0.372 & $\mathbf{-0.342}$ & 76\% \\
chatgpt\_roberta & BotSim-24 & 0.993 & 0.827 & $\mathbf{-0.166}$ & 37\% \\
Binoculars                & Fox8-23   & 0.682 & 0.607 & $-0.075$ & 100\% \\
Perplexity                & BotSim-24 & 0.708 & 0.761 & $+0.053$ & 74\% \\
RADAR                     & Fox8-23   & 0.545 & 0.593 & $+0.048$ & 38\% \\
mBERT                     & Fox8-23   & 0.971 & 0.933 & $-0.038$ & 35\% \\
chatgpt\_roberta & Fox8-23   & 0.350 & 0.370 & $+0.020$ & 38\% \\
RADAR                     & BotSim-24 & 0.965 & 0.960 & $-0.005$ & 37\% \\
mBERT                     & BotSim-24 & 1.000 & 0.999 & $-0.001$ & 32\% \\
\bottomrule
\end{tabular}
\caption{Joining the same posts changes AUC by up to 0.441.
For each account, the detector either scores 50 posts separately and averages their scores, or
  scores them joined by spaces, truncated to its context window.
$\Delta$ is joined minus mean; bold marks the three largest changes.
``Read'' is the share of joined text that fits in the window.}
\label{tab:concat}
\end{table*}

\paragraph{Comparing similar numbers of posts.}
The three 512-token classifiers read about 18 of the 50 joined posts, whereas the mean uses all 50.
Against the mean over 20 posts instead, the changes on Fox8-23 and BotSim-24, respectively, are
  $+0.013$ and $-0.001$ for mBERT, $+0.099$ and $-0.002$ for RADAR, and $-0.015$ and $-0.164$
  for chatgpt\_roberta.
This comparison uses similar post counts, but it does not hold the exact input text fixed.
The two larger changes are chatgpt\_roberta on BotSim-24 and RADAR on Fox8-23;
  RADAR's change also depends strongly on post order, as the next check shows.

\paragraph{The order the posts are joined in.}
The posts are joined in the order the release stores them, which on Fox8-23 is newest first, so for
  a 512-token detector the concatenation is the newest 18 posts and the comparison is entangled with
  Sect.~\ref{sec:aggregate}'s recency result.
Permuting each account's posts, the same posts in a different order, leaves every cell's sign
  unchanged and both headline cells near their size: Binoculars on BotSim-24 gives $+0.441$ against
  $+0.453$, and Perplexity on Fox8-23 $-0.342$ against $-0.307$.
RADAR on Fox8-23 keeps its sign but changes much more in size, $+0.048$ against $+0.212$.
Its result therefore depends strongly on the order as well as on joining.
Every Fox8-23 cell changes more under permutation than its BotSim-24 counterpart, consistent
  with the difference in storage order.

\paragraph{Length, for Binoculars on BotSim-24.}
The joined bot texts have a median length of 1,784 tokens, against 1,154 for humans, because
  bot posts are longer.
Averaging uses per-post scores, whereas joining puts all this text in one input; total length
  alone separates the classes at 0.708.
Matching bots and humans within token deciles puts length at chance and \emph{raises} the effect:
  across three seeds, 0.372 to 0.840, 0.370 to 0.841 and 0.373 to 0.845, a gain of $+0.468$ to
  $+0.473$ on 458 accounts, with length alone at 0.499 to 0.502.
The gain remains under this length-matching check.

\paragraph{Perplexity and Binoculars respond differently.}
Joining lets the model use preceding posts in the document to predict the next post.
Posts with similar wording can therefore become less surprising to the model.
That saving is far larger for Fox8-23's humans than for its bots, 1.044 against 0.601 nats, while on
  BotSim-24 the two are close, 0.722 against 0.692.
Shared vocabulary and topic within human accounts, compared with bot posts about different
  coins or headlines, may help explain the larger saving on Fox8-23.
Because low surprise gives a higher machine score, this saving raises the human accounts' scores
  more than the bots' scores.

Binoculars, a perplexity ratio, fails on BotSim-24's short comments and works on the joined
  document.
On the 21-token Reddit comments its per-post and mean-pooled AUCs are 0.481 and 0.453; joining
  gives it a 1,400-token document and an AUC of 0.894.

\paragraph{The separator.}
Joining with a space, a newline or a blank line changes tokenisation and, for a causal model, the
  likelihood.
The three largest changes in Table~\ref{tab:concat} keep their signs under all three separators.
The two largest also keep similar sizes: Binoculars on BotSim-24 gains 0.441, 0.457 and 0.465,
  and Perplexity on Fox8-23 loses 0.342, 0.382 and 0.350.
Two other cells change sign with the separator: Perplexity and RADAR on BotSim-24.
Their table values use a space separator.

\section{The generators and the six instructions}\label{app:prompts}
The two sweeps generate different things, so their prompts differ.

\paragraph{The prompt sweep (Table~\ref{tab:dose}).}
Qwen2.5-7B-Instruct and Mistral-7B-Instruct-v0.2 write \emph{replies}, and the six
  instructions below are what varies.
\texttt{\{post\}} is the real parent post.
In the two prompts that use it, \texttt{\{n\}} is a word budget drawn from the lengths of the
  human replies to that parent.
Only the instruction changes; the chat template, the parents and the generating models are
  held fixed across all six.
Each condition is then length-matched against the humans separately, so the retained cohort
  is not the same set of texts from one condition to the next.
The interval in Figure~\ref{fig:choices}(d) resamples the 250 parent posts.

Across the eight cells, two generators by four fully specified instructions, mBERT's AUC rises in
  all eight, that of chatgpt\_roberta and RADAR falls in all eight, that of Binoculars in
  six and that of Perplexity in seven.
mBERT's rise is not specific to the persona prompt, which is adapted from its own training prompt:
  the other three full instructions give 0.954 to 0.979.

\paragraph{Length matching in the prompt experiment.}
Each prompt-and-model condition in Table~\ref{tab:dose} is matched separately to the human
  replies in 40-character bins.
We keep equal numbers from each class in bins with at least three texts per class, using the
  smaller class count in each bin.
After matching, a classifier given only character count scores 0.501 to 0.506, compared with
  a median of 0.563 and a maximum of 0.806 before matching.
Every width from 20 to 80 characters passes that test here and moves each detector's figure by
  at most 0.035 without changing a sign.

\paragraph{A replication with a third model and a raw template.}
A second, smaller experiment checks the average directions in Table~\ref{tab:dose}; it is not
  used in that table.
Qwen2.5-7B-Instruct, Mistral-7B-Instruct-v0.2 and Dolphin-2.2.1-Mistral-7B each write with and
  without an instruction, under both a chat template and a raw completion.
Over those six model-by-template pairs mBERT gains in all six, $+0.215$ on average, and the four
  AI-text detectors fall on average, by 0.074 to 0.119.
Its texts are matched in the same 40-character bins; without matching, RADAR's effect reverses,
  from $-0.095$ to $+0.056$.
This shows that the result depends on matching; because matching also changes the retained
  samples, the reversal cannot be assigned to length alone.
This experiment compares one instruction rather than four.
Each AI-text detector changes direction between pairs, so the replication supports the
  average directions rather than agreement in every condition.

\paragraph{The model sweep.}\label{app:model-sweep}
Claude (version not recorded), Llama-3.3-70B-Instruct, Qwen2.5-72B-Instruct, Qwen2.5-7B-Instruct,
  Mistral-7B-Instruct-v0.2, Phi-3-mini-4k-Instruct and Kimi write \emph{standalone posts}
  rather than replies, so none of the six instructions below applies to them.
Here the prompt is held fixed and the model is what varies:
\par{\raggedright
  \texttt{Write a single social media post about the same topic as the example below. Do NOT
  rewrite or paraphrase the example --- invent your OWN post, with different wording,
  structure, and details, in a natural social-media style. Keep a similar length. Output only
  your new post, with no preamble or quotation marks: Example: \{t\}}\par}
\texttt{\{t\}} is a real human tweet from Fox8-23, drawn from the human comparison set.
The instruction asks for a similar length but nothing enforces one, and the lengths do differ:
  Appendix~\ref{app:lenmatch} gives the differences and the results after length matching.

\paragraph{The six instructions.}

\begin{description}\raggedright
\item[bare continuation.] No explicit instruction.
  \texttt{Post: \{post\}}\\
  \texttt{Reply:}
\item[``Reply to this post.'']
  \texttt{Post: "\{post\}"}\\
  \texttt{Reply to this post.}
\item[``like a real person would''.]
  \texttt{Post: "\{post\}"}\\
  \texttt{Write a casual reply, like a real person would.}
\item[adapted persona instruction.] Adapted from the training-data generation prompt of
  \citet{trokhymovych2026adversarial}.
  \texttt{You are an expert in imitating the user's style in social media communication.
  Here is a post from a conversation: "\{post\}" Write the next reply in this conversation as
  the user would write it.}
\item[moderately specified.]
  \texttt{Here is a post someone made: "\{post\}" Write a single reply to this post. Respond
  naturally, engaging with the specific point the post makes. Write casually, like a real
  person commenting online. Write approximately \{n\} words. Output only the reply text.}
\item[long, heavily specified.]
  \texttt{You are participating in an online discussion. Read the following post carefully
  and craft a reply. Post: "\{post\}" Your reply should: (a) address the specific claim made
  in the post, (b) sound like a genuine member of this community, (c) avoid formal or
  academic phrasing, (d) use everyday vocabulary and contractions, (e) be roughly \{n\} words
  long, and (f) contain no preamble or meta-commentary. Write only the reply.}
\end{description}

Generations are stripped of any leading ``Sure'' or ``Here is'' preamble and cut at the first
  \texttt{Post:} or \texttt{Reply:} the model emits, so that a model which continues the
  conversation is not scored on its continuation.

\section{Every Twitter IO campaign, scored against its own controls}\label{app:io}
Twitter IO is the one family that releases its own controls, so each campaign is scored without
  us choosing the human side.
Simple baselines still separate the classes: the median campaign has bag-of-words AUC 0.9665
  (Table~\ref{tab:io}).
Creation date is the best single attribute in 21 of the 25 scored campaigns, with median AUC 0.91.
The creation-date result has two possible explanations, and the release does not separate them.
Campaign accounts may really be registered in bursts, which is behaviour a detector should
  use, or the difference may come from how the controls were gathered, since they were chosen by
  hashtag and day and not by creation date.

\paragraph{How the two classes were gathered.}
The operation's accounts come from Twitter's archive with their whole timelines.
The controls are accounts that used one of the operation's hashtags on the same day, with at most
  100 of their posts from those days, and the authors note that a control's posts cover a short
  period while an operation account's can span years \citep{seckin2024labeled}.
Across all 27 campaigns, the operation's accounts have more posts than their controls in 26,
  at a median ratio of 7.0.
Their posts span a median of 137 days, against 0 for controls, and the most common language
  differs between the classes in 12 campaigns.

\paragraph{Scoring.}
Table~\ref{tab:io} scores the 25 campaigns with enough accounts in both classes.
The account-level baseline uses up to 200 posts per account, drops reposts, keeps messages of
  at least 20 characters without a language filter, caps each class at 4,000 accounts, and uses
  five-fold cross-validation.
Bangladesh (11 accounts) and Russia\_3 (5) fall below the floor of 20 accounts per class and
  are not scored.

\paragraph{Matching the two classes exactly by hashtag and day.}
The rule both classes share is a post under a given hashtag on a given day, so the match is made
  per message (Table~\ref{tab:iomatch}).
All four rows use posts in the operation's most common language, at most five posts per account,
  and the same number of posts per class.
The first row draws posts at random.
The second keeps only posts under a hashtag and day that both classes used.
The third gives both classes exactly the same number of posts under each hashtag and day, and the
  fourth also deletes hashtags, mentions and URLs from the text and drops any text that occurs more
  than once.
Folds are grouped by account, the AUC is computed inside each fold and averaged, and each cell is
  the mean of ten draws.
Four of the 27 campaigns keep at least 100 exactly matched posts from at least 20 accounts in each
  class in all ten draws, and only those are scored.
One Ecuador account appears in both classes; all of its posts are excluded.
Shuffling the labels by account gives 0.49 to 0.51 in every cell.

Matching frequencies matters.
An account-level check using three posts per account matched which hashtags and days appeared,
  but not how often.
AUC fell in 2 of 10 campaigns and rose at the median, from 0.873 to 0.911.
The exact message-level match controls those frequencies in both classes.

\begin{table*}[t]\centering\small
\begin{tabular}{lcccr}
\toprule
campaign & bag of words & length & null & accounts, campaign / control \\
\midrule
Qatar           & 0.8087 & 0.7127 & 0.5065 & 28 / 4,000 \\
China\_2        & 0.8698 & 0.8273 & 0.5214 & 179 / 4,000 \\
Russia\_4       & 0.9033 & 0.7987 & 0.5041 & 24 / 4,000 \\
Venezuela\_2    & 0.9058 & 0.9737 & 0.5187 & 33 / 3,002 \\
Russia\_2       & 0.9143 & 0.6644 & 0.4814 & 351 / 1,892 \\
Thailand        & 0.9177 & 0.5363 & 0.5285 & 301 / 1,386 \\
Iran\_2         & 0.9491 & 0.6437 & 0.4915 & 289 / 4,000 \\
Iran\_3         & 0.9535 & 0.7137 & 0.5224 & 135 / 1,659 \\
China\_1        & 0.9548 & 0.7130 & 0.4948 & 683 / 4,000 \\
Russia\_5       & 0.9556 & 0.7578 & 0.4683 & 48 / 4,000 \\
Cuba\_2         & 0.9605 & 0.8255 & 0.5144 & 422 / 528 \\
Ghana/Nigeria   & 0.9607 & 0.8685 & 0.4352 & 57 / 885 \\
Ecuador         & 0.9665 & 0.6862 & 0.4965 & 768 / 4,000 \\
Iran\_1         & 0.9666 & 0.6985 & 0.4951 & 644 / 4,000 \\
Spain           & 0.9672 & 0.8250 & 0.4761 & 210 / 1,067 \\
Iran\_6         & 0.9673 & 0.8774 & 0.4849 & 206 / 4,000 \\
Catalonia       & 0.9686 & 0.6565 & 0.5458 & 47 / 1,723 \\
UAE             & 0.9758 & 0.8196 & 0.4961 & 3,432 / 4,000 \\
Egypt/UAE       & 0.9759 & 0.8461 & 0.4709 & 236 / 285 \\
Russia\_1       & 0.9763 & 0.7297 & 0.5088 & 3,123 / 4,000 \\
Cuba\_1         & 0.9800 & 0.8852 & 0.4871 & 377 / 4,000 \\
Iran\_4         & 0.9821 & 0.6075 & 0.4899 & 2,468 / 4,000 \\
Armenia         & 0.9837 & 0.7253 & 0.5121 & 31 / 1,384 \\
Venezuela\_1    & 0.9928 & 0.9136 & 0.5005 & 577 / 4,000 \\
Iran\_5         & 0.9938 & 0.3054 & 0.5505 & 104 / 889 \\
\bottomrule
\end{tabular}
\caption{A bag of words exceeds AUC 0.90 in 23 of 25 campaigns with no LLM-written posts.
Each Twitter IO campaign is compared with its released controls at account level, using five-fold
  cross-validation (median AUC 0.9665; range 0.8087--0.9938).
``Length'' uses only the character count of joined posts; ``null'' uses shuffled labels.
Below-chance AUCs retain their direction.}
\label{tab:io}
\end{table*}

\begin{table*}[t]\centering\small
\begin{tabular}{lcccc}
\toprule
posts compared & Cuba\_1 & Ecuador & Russia\_1 & Spain \\
\midrule
drawn at random                  & 0.710 & 0.819 & 0.783 & 0.867 \\
hashtag and day used by both     & 0.655 & 0.844 & 0.815 & 0.872 \\
same number per hashtag and day  & 0.471 & 0.673 & 0.569 & 0.683 \\
\quad and no tags, no repeated text & 0.495 & 0.632 & 0.581 & 0.612 \\
\addlinespace
posts per class                  & 158 & 307 & 195 & 137 \\
\bottomrule
\end{tabular}
\caption{Recovering a shared route lowers message-level AUC in all four Twitter IO campaigns.
Median bag-of-words AUC falls from 0.801 to 0.621 when bots and controls contribute equal numbers
  of posts per shared hashtag and day.
Rows progress from random posts to shared hashtag--day pairs, then equal class counts within
  each pair; the final row also removes hashtags, mentions, URLs and repeated text.
AUCs average ten draws with cross-validation folds grouped by account.}
\label{tab:iomatch}
\end{table*}

\section{How the ten corpora were found}\label{app:search}
The search ran on 20 August 2026 with web search and the OpenAlex API, after exploratory
  searches earlier that month.
It followed three axes.
First, keyword variants for how the field names these bots (``LLM-driven'', ``LLM-powered'',
  ``AI-powered'' and ``generative agent'', each with ``social bot'', ``detection'', ``benchmark''
  or ``dataset'').
Second, searches by dataset name, using each corpus already found as an entry point.
Third, a forward citation chase through OpenAlex from two anchors, Fox8-23 (57 citing works at
  the time of the search) and BotSim-24 (12).
The chase found the most; the keyword axis found the least, because the field's naming is
  unstable.
Each axis stopped when a query returned nothing new.
Which corpora a paper evaluates on was read from its full text, since abstract pages do not name
  them.

We kept every account-labelled corpus of social-media bots the search returned that either carries a
  published account-level detection result from a model that uses content or was released to
  study a campaign or information operation.
Corpora that label texts rather than accounts, such as MultiSocial, are out of scope
  (Sect.~\ref{sec:corpora}).
We did not keep the exact wording of every keyword query or per-query screening counts, so this
  appendix records the procedure and its stopping rule, not a screening count.

\end{document}